\documentclass[conference,letterpaper,screen]{IEEEtran}

\usepackage{balance}
\usepackage{cite}
\usepackage{amsmath,amssymb}
\usepackage[table]{xcolor} 
\usepackage[normalem]{ulem}
\usepackage{graphicx}
\usepackage[caption=false,font=footnotesize]{subfig}
\usepackage{tikz}
\usetikzlibrary{arrows.meta, positioning}
\usetikzlibrary{backgrounds, fit, arrows.meta, shapes.geometric, shadows}
\usepackage{booktabs}
\usepackage{tabularx}
\usepackage{multirow}
\usepackage{makecell}
\usepackage{listings}
\usepackage{enumitem}
\usepackage{xspace}
\usepackage{comment}
\usepackage{fontawesome5}
\usepackage[framemethod=TikZ]{mdframed}
\usepackage[T1]{fontenc}

\usepackage{xurl}
\usepackage[hidelinks]{hyperref}
\usepackage[nospread,noshrink]{flushend}

\newmdenv[
  linecolor=gray!40,
  linewidth=1pt,
  roundcorner=2pt,
  backgroundcolor=gray!5,
  innertopmargin=6pt,
  innerbottommargin=6pt,
  innerleftmargin=8pt,
  innerrightmargin=8pt
]{rqbox}

\newcommand{\greybox}[1]{%
  \vspace{1ex}
  \par\noindent
  \begingroup
    \setlength{\fboxrule}{0pt}%
    \setlength{\fboxsep}{1pt}%
    \colorbox{gray!10}{%
      \parbox[b]{\dimexpr\linewidth-2\fboxsep\relax}{%
        \setlength{\parindent}{0pt}%
        \noindent\ignorespaces#1%
      }%
    }%
  \endgroup
  \par
}

\newcommand{\goodDown}[1]{\textcolor{green!60!black}{#1}}
\newcommand{\badUp}[1]{\textcolor{red!70!black}{+#1}}

\newcommand{\up}[1]{\textcolor{green!60!black}{+#1}}
\newcommand{\upv}[1]{\textcolor{green!60!black}{#1}}
\newcommand{\down}[1]{\textcolor{red!70!black}{#1}}

\newcommand{\ie}{i.e.\xspace}
\newcommand{\eg}{e.g.,\xspace}

\usepackage{adjustbox}
\newlength{\cropw}
\newcommand{\cropfig}[3][]{\setlength{\cropw}{#2}%
  \adjustbox{width=\cropw, min height=0.5625\cropw,
    Clip={.5\width-.5\cropw} {.5\height-.28125\cropw} {.5\width-.5\cropw} {.5\height-.28125\cropw}}%
  {\includegraphics[#1]{#3}}}

\newcommand{\gthreepro}{G3-Pro}
\newcommand{\gpro}{G-Pro}
\newcommand{\gflash}{G-Flash}
\newcommand{\qThirtyTwoB}{Q-32B}
\newcommand{\qSevenB}{Q-7B}
\newcommand{\iSeventyEightB}{I-78B}
\newcommand{\iEightB}{I-8B}

\newcommand{\nclips}{270}
\newcommand{\nbuggy}{135}
\newcommand{\nclean}{135}
\newcommand{\ngames}{10}
\newcommand{\nmodels}{7}
\newcommand{\nmrs}{152}
\newcommand{\ngeneric}{32}
\newcommand{\ngamespecific}{120}

  \newcommand{\detectanymodel}{73}   
  \newcommand{\flaganymodel}{95}     
  \newcommand{\crossmodelmisslo}{66} 
  \newcommand{\crossmodelmisshi}{71} 

\newcommand{\pp}{\,pp}

\lstdefinestyle{prompt}{
  basicstyle=\footnotesize\ttfamily,
  frame=single, framerule=0.4pt, framesep=3pt,
  backgroundcolor=\color{gray!8},
  xleftmargin=4pt, xrightmargin=4pt,
  breaklines=true, breakatwhitespace=true,
  breakautoindent=false, breakindent=0pt,
  columns=fullflexible, keepspaces=false,
  showstringspaces=false, captionpos=b, abovecaptionskip=5pt,
  aboveskip=0pt, belowskip=0pt
}

\begin{document}
\newcommand{\mr}{MR\xspace}
  \newcommand{\tname}{\textsc{GlitchGuard}\xspace}
\newcommand{\geminipro}{Gemini 2.5 Pro\xspace}
\newcommand{\geminiflash}{Gemini 2.5 Flash\xspace}
\newcommand{\geminithreepro}{Gemini 3.1 Pro\xspace}

\newenvironment{packed_itemize}{

\begin{list}{\labelitemi}{\leftmargin=0.4em}
 \setlength{\itemsep}{0pt}
 \setlength{\parskip}{0pt}
 \setlength{\parsep}{0pt}   
 \setlength{\topsep}{0pt} 
 \setlength{\partopsep}{0pt}
 }{\end{list}
}

\newenvironment{packed_enumerate}{

\begin{enumerate}[label=\arabic*.,leftmargin=0.1em]
 \setlength{\itemsep}{0.7pt}
 \setlength{\parskip}{0pt}
 \setlength{\parsep}{0pt} 
 \setlength{\topsep}{0pt}
 \setlength{\partopsep}{0pt}
}{\end{enumerate}

}

\title{\tname: Physics-Grounded Visual Property Testing for Video Games} 

\author{
\IEEEauthorblockN{
Giorgi Merabishvili\IEEEauthorrefmark{1},
Mohsen EsfandyariDoulabi\IEEEauthorrefmark{1},
Andrea Stocco\IEEEauthorrefmark{2}\IEEEauthorrefmark{3},
Marcelo d'Amorim\IEEEauthorrefmark{1}}
\IEEEauthorblockA{
\IEEEauthorrefmark{1}North Carolina State University\\
\IEEEauthorrefmark{2}Technical University of Munich
\quad
\IEEEauthorrefmark{3}fortiss GmbH\\
\{gmerabi,mesfand,mdamori\}@ncsu.edu
\quad
andrea.stocco@tum.de}
}

\newcommand{\rqone}{How effective is \tname\ at detecting bugs?}
\newcommand{\rqtwo}{Which property classes are associated with detection improvements?}
\newcommand{\rqthree}{What are the sources of \tname's remaining detection failures?}

\newcommand{\repourl}{\url{https://doi.org/10.5281/zenodo.19252336}}

\maketitle
\renewcommand{\arraystretch}{0.9}

\begin{abstract}
Testing video games relies on labor-intensive manual inspection to catch visual bugs such as clipping, physics violations, and animation glitches. Vision-Language Models (VLMs) could automate it, yet without property guidance they lack a specification of correct behavior, causing them to miss bugs that deviate from expected physics but remain visually plausible. Our key insight is that visually distinct bugs across games and engines can violate the same physical property, which can then be encoded as a visual oracle. We propose \tname{}, a property-testing technique that augments VLM prompts with visual properties of correct gameplay whose violations signal bugs, with a catalog of \ngeneric{} generic physics-grounded properties and \ngamespecific{} game-specific properties spanning \ngames{} open-world titles. On \nclips{} clips (\nbuggy{} buggy, \nclean{} clean) from \ngames{} games and seven VLMs of different sizes and architectures, the game-specific configuration improves recall on every model by 5.2--14.8 percentage points and precision, the fraction of bug reports whose description is correct, on every model (to 50.0--67.7\%). \geminithreepro{} reaches 65.9\% recall, a 14.8-point improvement, and \geminiflash{} reaches 40.0\%, surpassing the unguided \geminipro{} baseline of 31.9\% at 3.5$\times$ lower logged token cost per clip. Structured title-specific guidance thus improves detection across model scales without training or game-engine access and can be more cost-effective than using a larger unguided model.
\end{abstract}


\section{Introduction}\label{sec:intro}

Visual bugs (\eg{} clipping, physics violations, animation errors, rendering glitches) are among the most common and disruptive defects in video games, yet catching them relies on testers playing through the game repeatedly to spot anomalies~\cite{politowski2021survey,politowski2022towards}: a process that is costly, error-prone, and hard to scale to the pace of modern game development~\cite{politowski2021survey,ariyurek2021automated}.
Deciding automatically whether gameplay is correct is an instance of the oracle problem~\cite{weyuker1982oracles}: game requirements are informal and volatile, with no explicit behavioral specification~\cite{politowski2021survey} against which an execution can be checked.

Vision-Language Models (VLMs) can analyze gameplay videos and describe anomalies in natural language, and have been applied to glitch detection~\cite{glitchagent2025} and bug-frame retrieval~\cite{lu2025automated}.
However, the best models reach only 78–83\% glitch-detection accuracy, and some open-weight models label almost every glitched sample as clean~\cite{videogameqabench2025}, and their positive reports are unreliable: a clean clip may be falsely flagged, or a buggy clip may be given the wrong defect description.

\begin{figure}[t]
    \centering
    \setlength{\tabcolsep}{2pt}
    \renewcommand{\arraystretch}{0}
    \begin{tabular}{@{}c@{\hspace{4pt}}ccc@{}}
        & \small Cyberpunk 2077 & \small Fallout~4 & \small RDR2 \\[2pt]
        \rotatebox{90}{\scriptsize\textbf{~~Collision}} &
        \cropfig[decodearray={0 1.0 0 1.0 0 1.0}]{0.29\linewidth}{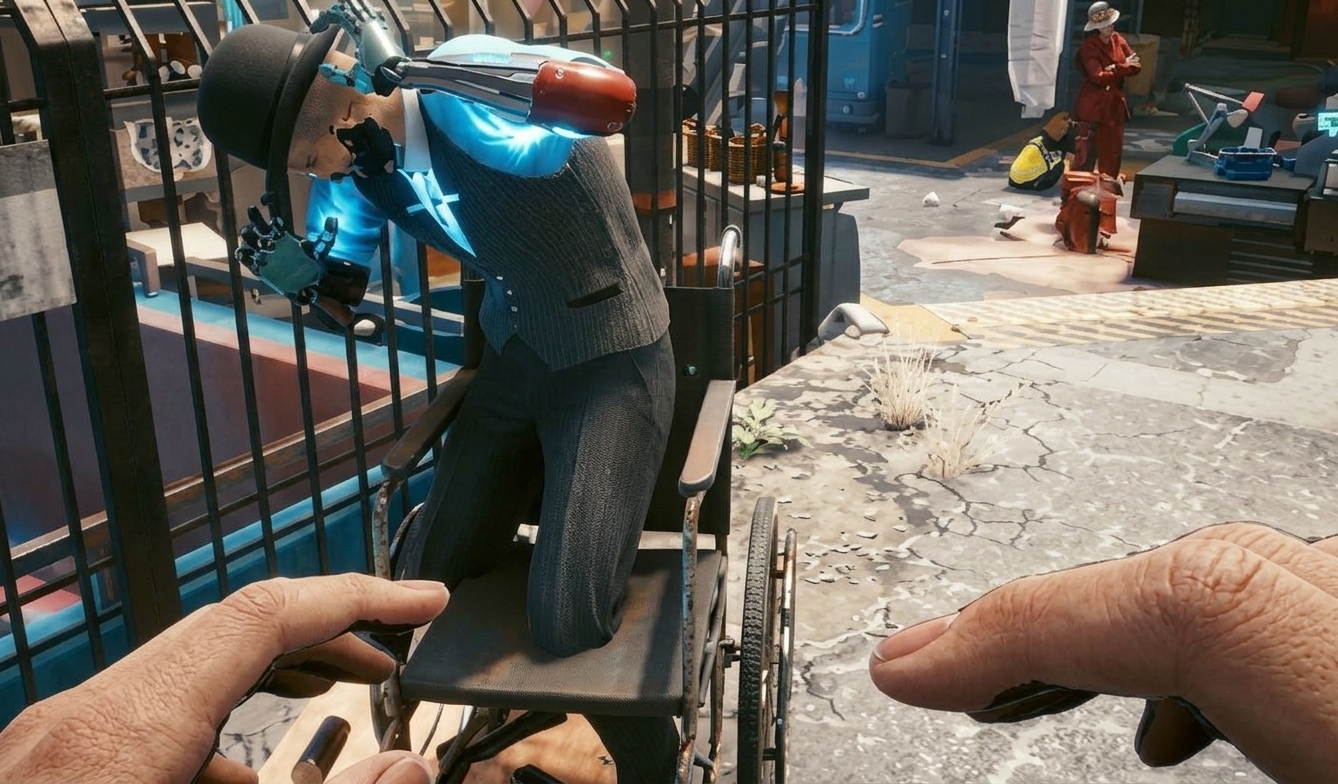} &
        \includegraphics[width=0.29\linewidth]{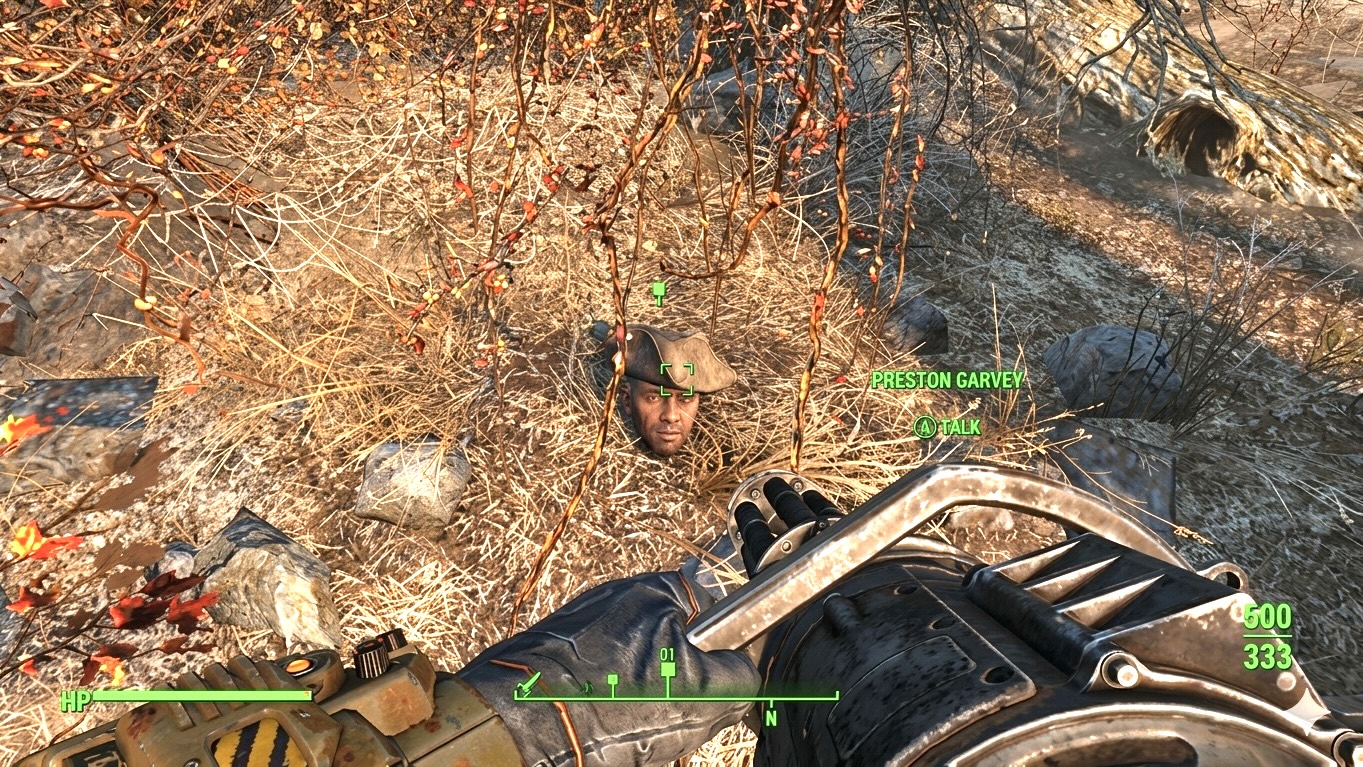} &
        \includegraphics[width=0.29\linewidth]{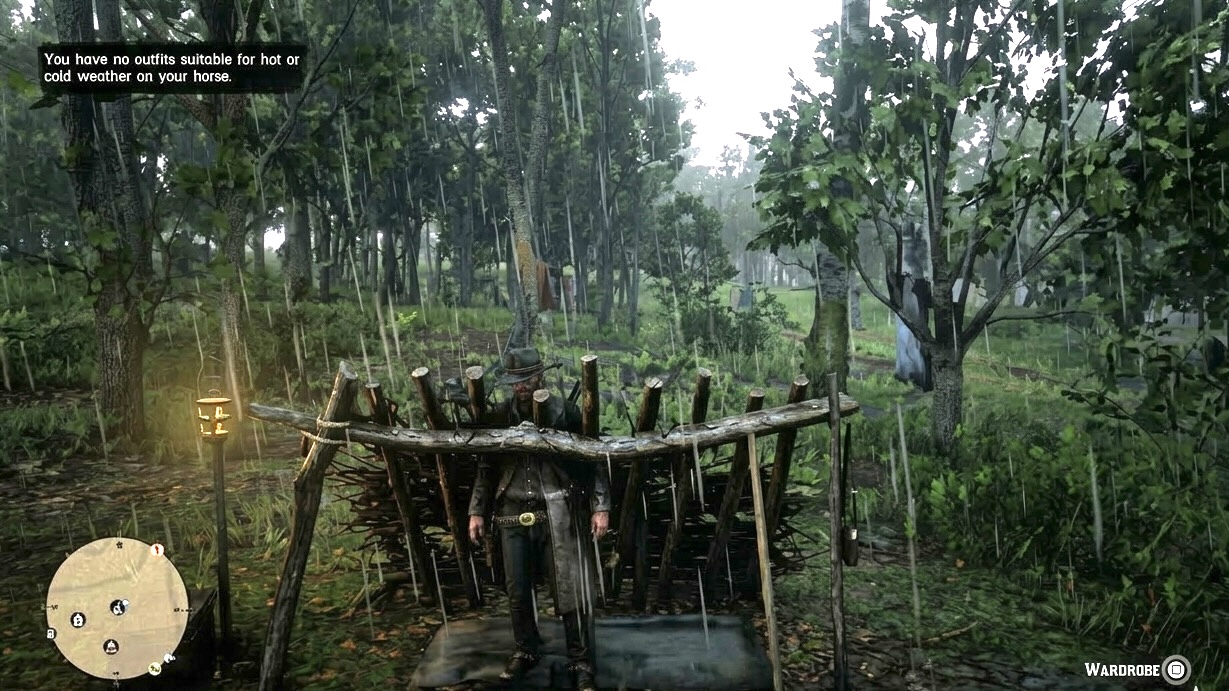} \\[5pt]
        & \small Skyrim & \small GTA~V & \small RDR2 \\[2pt]
        \rotatebox{90}{\scriptsize\textbf{~~~Gravity}} &
        \includegraphics[width=0.29\linewidth]{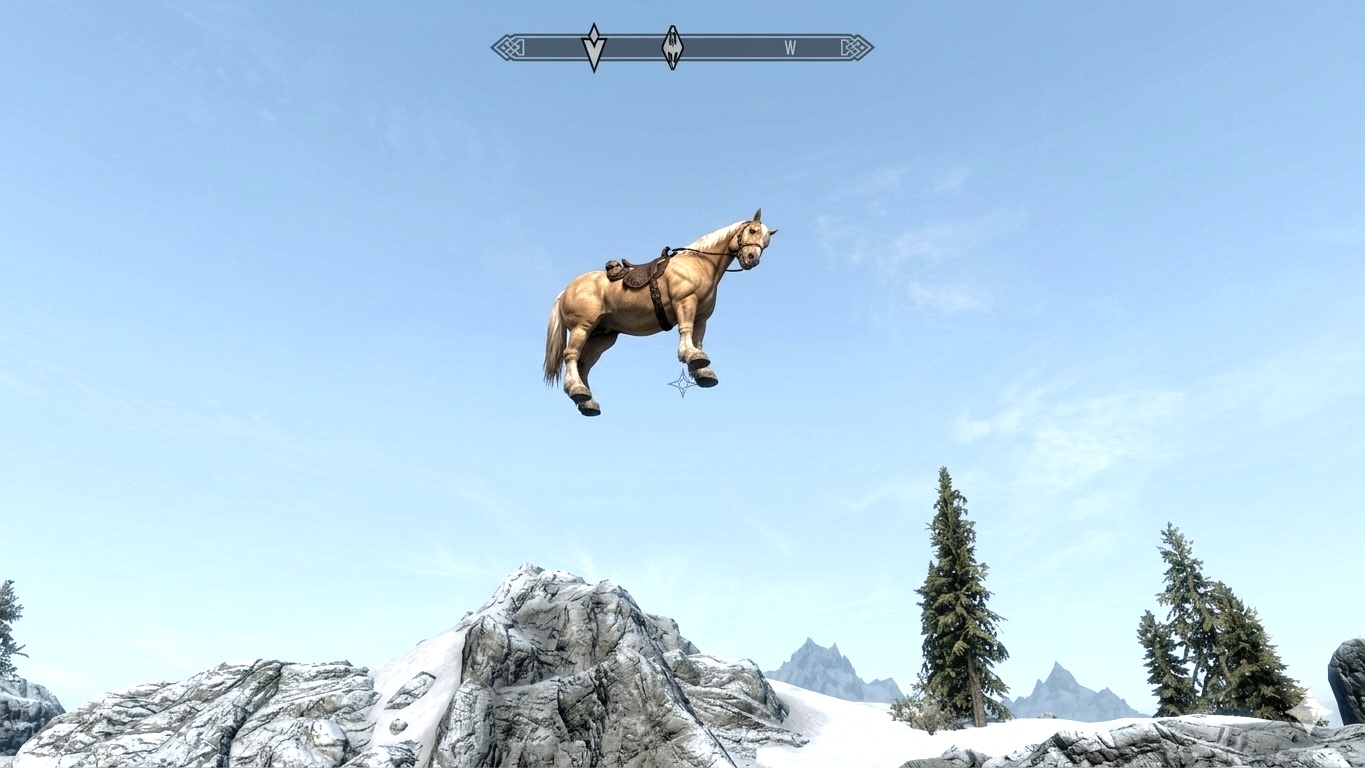} &
        \includegraphics[width=0.29\linewidth]{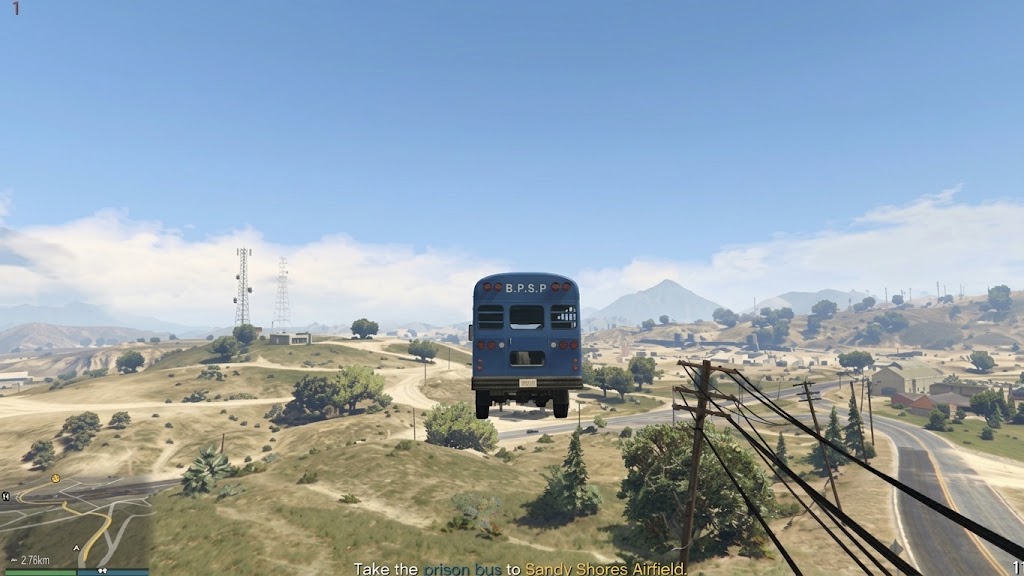} &
        \includegraphics[width=0.29\linewidth]{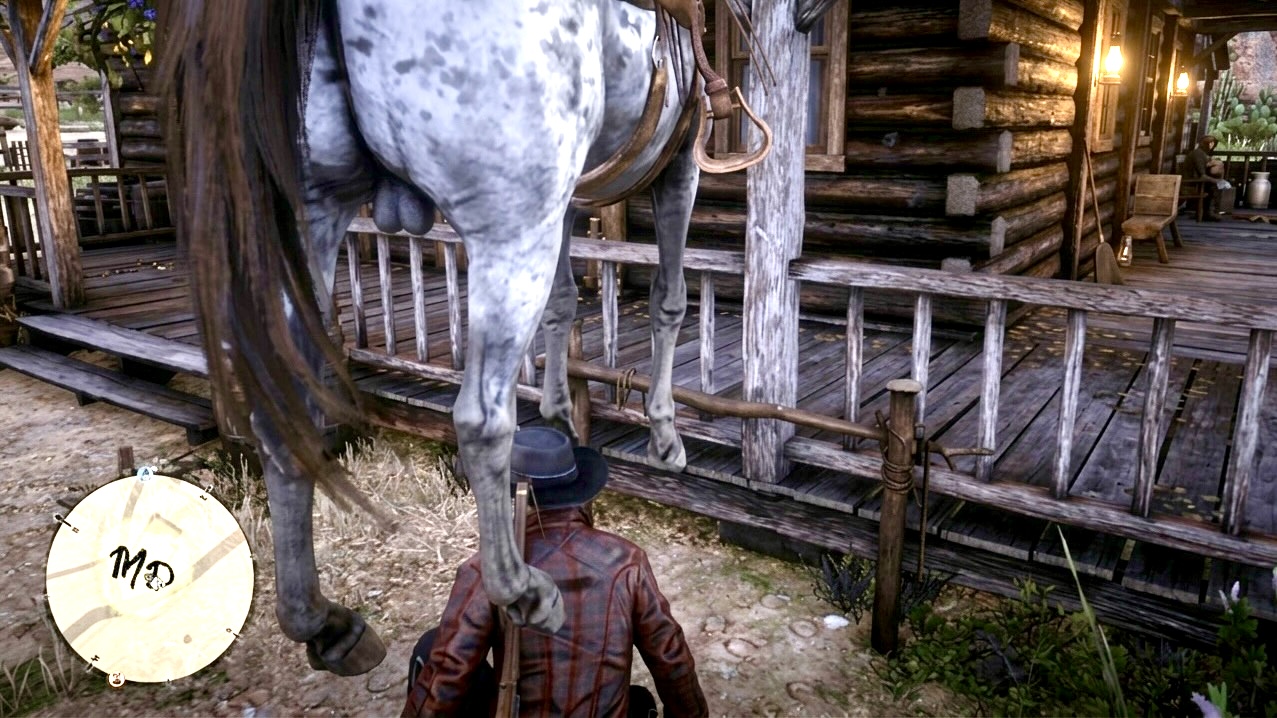} \\
    \end{tabular}
    
     \caption{Similar violations recurring across games and engines. Frames are cropped screenshots from the original clips, upscaled with Gemini for readability (see Acknowledgment).} 
    \label{fig:bug-examples}
    
\end{figure}

A broad class of video game bugs manifests as violations of \emph{shared physical properties}---constraints that hold across games regardless of setting or art style: solid objects should block movement, gravity should pull unsupported objects downward, character animations should remain consistent with visible motion.
Figure~\ref{fig:bug-examples} shows such violations recurring across five games and three engines: the same property fails regardless of setting or art style.

We therefore propose \tname{}, a visual testing technique that encodes each property as an oracle and adds it to VLM prompts, so the model checks whether it holds in a gameplay scene; a violation signals a potential bug. For example, \textit{``Are any body parts or characters visibly passing through walls, floors, or other solid objects?''} encodes the collision property. Since expected behavior differs between games, and even between similar events in one game (in ``The~Elder~Scrolls~V:~Skyrim''~\cite{game-skyrim}, a giant launching the player is intended; a launched bear is a bug), \tname{} also uses game-specific properties (\eg{} SK-001 asks about launched creatures).
The properties act as partial test oracles~\cite{weyuker1982oracles,barr2015oracle}. We mined \nmrs{} properties (\ngeneric{} generic and \ngamespecific{} game-specific for \ngames\ games) from community bug reports on Steam~\cite{steam-community} and GameFAQs~\cite{gamefaqs} with an LLM, and two authors validated each one. We evaluate \tname{} on \nclips{} video clips (\nbuggy{} buggy, \nclean{} clean) across \ngames{} open-world games with \nmodels{} VLMs of different scales. We compare a baseline without properties, $\tname_{g}$ with \uline{g}eneric properties, and $\tname_{s}$ with game-\uline{s}pecific properties, evaluated separately to isolate the benefit of title-specific knowledge. 

Overall, game-specific properties improve recall on all seven models by 5.2--14.8 percentage points and precision, the share of all bug reports that are correct, on every model (to 50.0--67.7\%); \geminiflash{} with properties reaches 40.0\% recall, above the unguided \geminipro{} baseline of 31.9\%.

Our contributions are (1)~\tname{}, with a catalog of \ngeneric{} generic and \ngamespecific{} game-specific properties across \ngames{} titles; (2)~a description-aware evaluation, which counts a detection as correct only when its description matches the ground-truth bug, on \nclips{} clips and \nmodels{} VLMs; and (3)~a dataset of \nclips{} annotated clips that extends GameBugDescriptions~\cite{taesiri2022large} with two titles and \nclean{} curated clean clips.

\begin{figure*}[t!]
\centering
\resizebox{\textwidth}{!}{%
\begin{tikzpicture}[
    node distance=0.8cm,
    flowlabel/.style={font=\normalsize, inner sep=0pt, above=3pt},
    proc/.style={
        rectangle, rounded corners=6pt, draw=blue!50!black, line width=1.0pt,
        fill=blue!8, minimum width=3.2cm, 
        minimum height=1.5cm, 
        text width=3.0cm, align=center, 
        font=\normalsize\linespread{0.8}\selectfont 
    },
    data/.style={
        rectangle, draw=black!50, line width=1.0pt,
        fill=orange!6, minimum height=0.4cm,
        align=center, font=\small
    },
    artifact/.style={
        rectangle, draw=black!60, line width=1.0pt,
        fill=orange!10, minimum width=2.5cm, 
        minimum height=1.5cm, 
        text width=2.3cm, align=center, 
        font=\normalsize\linespread{0.8}\selectfont
    },
    icon/.style={
        draw, rectangle, font=\small\bfseries,
        inner sep=3pt, minimum width=2.0cm, fill=white,
        drop shadow={opacity=0.1}
    },
    arrow/.style={-{Stealth[length=6pt, width=4pt]}, line width=1.0pt, draw=black},
    ioarrow/.style={-{Stealth[length=5pt, width=3pt]}, line width=1.0pt, draw=black},
    phaselabel/.style={font=\small\bfseries, text=black!65, inner sep=1pt}, 
    hicon/.style={
        circle, draw=orange!80!black, fill=orange!20,
        minimum size=0.4cm, font=\small,
        inner sep=0pt, line width=1.0pt, text=orange!80!black
    },
    groupbox/.style={draw=blue!25, fill=blue!1, rounded corners=6pt, line width=1.0pt, inner xsep=15pt, inner ysep=4pt}
]
\node[icon, draw=blue!80!black, text=blue!80!black] (s1) at (-4.2, 0.38) {\faSteam\ Steam};
\node[icon, draw=red!70!black, text=red!70!black] (s3) at (-4.2, -0.38) {\faGamepad\ GameFAQs};

\node[proc] (p1) at (-0.4, 0) {
    \textbf{Community}\\
    \textbf{Data Mining}\\[0pt]
    {\small Crawl and Collect}\\
    {\small Bug Reports}
};
\node[phaselabel, above=0.01cm of p1] (l1) {Step 1};

\draw[ioarrow] (s1.east) -- ([yshift=0.38cm]p1.west);
\draw[ioarrow] (s3.east) -- ([yshift=-0.38cm]p1.west);

\node[proc, right=1.1cm of p1, minimum width=3.9cm, text width=3.7cm] (p2) {
    \textbf{LLM-Based}\\
    \textbf{Property Generation}\\[0pt]
    {\small Structure}\\
    {\small Reports into Properties}
};
\node[phaselabel, above=0.01cm of p2] (l2) {Step 2};
\node[data, minimum width=2.2cm, text width=2.8cm, below=0.3cm of p2] (tmpl) {Property Template};
\draw[ioarrow] (tmpl.north) -- (p2.south);

\node[proc, right=1.6cm of p2, minimum width=4.6cm, text width=4.4cm] (p3) {
    \textbf{Manual Revision and}\\
    \textbf{Negotiated Agreement}\\[0pt]
    {\small Review, Validate}\\
    {\small \& Reach Consensus}
};
\node[phaselabel, above=0.01cm of p3] (l3) {Step 3};
\node[hicon, below=0.1cm of p3] (h3) {\faUser}; 

\node[artifact, right=1.7cm of p3] (mrout) {
    \textbf{Properties}\\[0pt]
    {\small Generic Properties}\\
    {\small Game-Specific Properties}
};


\node[proc, below=2.3cm of p1, xshift=3.53cm] (p5) {
    \textbf{Prompt}\\
    \textbf{Construction}\\[0pt]
    {\small Baseline vs.}\\
    {\small Property-augmented}
};
\node[phaselabel, above=0.01cm of p5] (l5) {Step 4};
\node[icon, draw=green!50!black, text=green!50!black] (ds) at ([yshift=0.38cm]p5.west -| s1) {\faFilm\ Clips};
\node[data, minimum width=2.2cm, text width=2.8cm, left=0.5cm of p5, yshift=-0.35cm] (pt) {Prompt Template};
\draw[ioarrow] (ds.east) -- (ds.east -| p5.west);
\draw[ioarrow] (pt.east) -- (pt.east -| p5.west);

\node[proc, right=1.5cm of p5] (p6) {
    \textbf{VLM}\\[0pt]
    {\small VLM Inference}\\
    {\small and Classification}
};
\node[phaselabel, above=0.01cm of p6] (l6) {Step 5};

\node[artifact, right=2.4cm of p6, minimum width=3.0cm, text width=2.8cm] (out) {
    \textbf{Results}\\[0pt]
    {\small Bug Descriptions}\\
    {\small Cited Property IDs}
};

\draw[arrow] (p1.east) -- node[flowlabel] {JSON} (p2.west);
\draw[arrow] (p2.east) -- node[flowlabel, text width=1.5cm, align=center] {cand.\\Properties} (p3.west);
\draw[arrow] (p3.east) -- node[flowlabel] {validated} (mrout.west);

\coordinate (interrow) at ([yshift=-0.36cm]tmpl.south -| mrout.south);
\coordinate (check-in) at ([xshift=-0.5cm]p5.north east);
\draw[line width=1.0pt, draw=black] (mrout.south) --
     node[left=3pt, inner sep=1pt, font=\normalsize] {checklists} (interrow);
\draw[arrow] (interrow) -- (interrow -| check-in) -- (check-in);

\draw[arrow] (p5.east) -- node[flowlabel] {prompts} (p6.west);
\draw[arrow] (p6.east) -- node[flowlabel] {output} (out.west);

\begin{scope}[on background layer]
    \node[groupbox, fit=(l1)(l3)(p1)(p3)(tmpl)(h3)] (g1) {};
    \node[groupbox, fit=(l5)(l6)(p5)(p6)(pt)] (g2) {};
\end{scope}

\node[above=-0.05cm of g1.north west, anchor=south west, xshift=0.4cm, font=\normalsize\bfseries\itshape, text=black!60] 
    {Property Miner (Offline)};
\node[above=-0.05cm of g2.north west, anchor=south west, xshift=0.4cm, font=\normalsize\bfseries\itshape, text=black!60] 
    {Gameplay Bug Detector (Online)};

\end{tikzpicture}%
}

\caption{The \tname{} pipeline: offline property mining (Steps~1--3, with manual validation~(\protect\tikz[baseline=-0.7ex]{\protect\node[circle,draw=orange!80!black,fill=orange!20,minimum size=0.32cm,inner sep=0pt,line width=0.5pt,text=orange!80!black,anchor=center]{\makebox[0pt]{\small\faUser}};}) in Step~3) and online bug detection (Steps~4--5). Rounded boxes are processes; sharp-cornered boxes are data.}

\label{fig:mr-pipeline}
\end{figure*}


\section{Background}\label{sec:background}


\noindent\textbf{Vision-Language Models.}
Vision-Language Models (VLMs) are multimodal neural networks that process visual and textual inputs to generate natural language outputs~\cite{bai2025qwen25vl, zhu2025internvl3}. Recent VLMs can be broadly divided into two categories: \emph{closed-weight} proprietary models (\eg{} Gemini~2.5 Pro) and \emph{open-weight} models (\eg{} Qwen2.5-VL and InternVL3). Closed-weight models typically accept video input and are accessible only via API, whereas open-weight models typically process short sequences of image frames and can be deployed locally. Both categories have shown promising results on visual understanding tasks~\cite{videogameqabench2025}, but their application to domain-specific problems like game bug detection remains limited by a lack of domain knowledge.

\noindent\textbf{The Oracle Problem and Property Testing.}
\label{sec:property-checking}
Games have no complete test oracle~\cite{weyuker1982oracles,politowski2021survey}, but developers can still specify properties of correct gameplay and flag executions that violate them. \tname{} is built on this concept: it treats the rendered gameplay video as the execution trace and uses the VLM to decide whether each property holds, requiring no access to the code of the game under test.

Formally, a visual property is a predicate $\phi$ over a gameplay video $v$ that must hold when gameplay is correct; a violation, $\neg \phi(v)$, signals a bug. \tname{} operationalizes each property as a natural-language check question that asks the VLM whether $\phi$ is violated in $v$, rather than as a machine-checkable formula over game state, which is unavailable without engine access. For example, the collision property requires that solid objects never visibly pass through each other during $v$: a frame in which a character passes through solid geometry violates the property and signals a clipping bug.

\noindent\textbf{LLM-as-a-Judge.}
Using LLMs to evaluate other LLMs has become standard practice~\cite{gu2024survey,zheng2024judging}.
The core idea is to use a capable language model as a proxy for human judgment, scoring model output against reference answers or quality criteria. Recent work has shown that LLM judges are more reliable when judgment is reduced to focused binary questions~\cite{rocketeval2025}. 


\section{\tname{}}
\label{sec:methodology} 

\tname\ is a property-testing technique for detecting bugs in gameplay videos. Fig.~\ref{fig:mr-pipeline} shows \tname's workflow, which consists of two phases. First, in an offline phase (Section~\ref{sec:mr-mining}), \tname\ mines bug reports from gaming community platforms (\eg{} Steam) to construct and validate visual properties. Second, in an online phase (\textsection~\ref{sec:phase-detection}), \tname\ detects bugs for a given video game. In this phase, \tname\ uses the obtained properties to assemble a checklist and uses it to prompt a VLM.

To illustrate, consider the RDR2 frame in Figure~\ref{fig:bug-examples} (bottom right), where a horse hovers in mid-air. The corresponding property check question is \emph{``Is an animal hovering above the ground, frozen motionless in the sky, or floating with no support?''} (RDR-003), directing the VLM to recognize this as a violation of the gravity property (\textsection~\ref{sec:intro}).

The property mining phase consists of three steps:
(1)~Collection of community bug reports from
gaming platforms such as Steam Community Discussions and GameFAQs,
(2)~LLM-based structuring of candidate
properties from raw data~(\textsection~\ref{sec:phase2}), and
(3)~manual revision and validation
(\textsection~\ref{sec:phase3}).
The output is a set of structured, deduplicated, and
human-validated properties expressed in natural language, which feed the bug detection phase
(\textsection~\ref{sec:phase-detection}).

\subsection{Visual Property Mining}\label{sec:mr-mining}
\subsubsection{Step 1: Community Data Mining}\label{sec:phase1}
In this step, a crawler takes a set of target game titles as input and collects their bug reports from two platforms: Steam Community Discussions and GameFAQs. For each game, the crawler extracts discussion threads and community posts, then filters them using keywords that target the visual and physics bug categories identified in prior game bug taxonomies~\cite{lewis2010,butt2023}, such as collision detection faults and invalid graphical representations. The corresponding search keywords include community terms such as ``clipping,'' ``floating,'' ``T-pose,'' and ``ragdoll''. Posts describing non-visual issues such as feature requests or gameplay balance opinions were excluded. The output is a JSON file per game containing the collected post and thread texts.

\subsubsection{Step 2: LLM-Based Property Generation}
\label{sec:phase2}
To transform raw bug reports into structured properties, the collected bug reports from Step~1 (\textsection~\ref{sec:phase1}) are
fed to Gemini~2.5~Pro via API alongside a property template that enforces a structured output format. 
Each candidate property reported must include a unique ID, a descriptive name, a natural-language check question phrased for a VLM, and a concrete example. The example guides manual validation but is not kept as a separate field in the final catalog.

Game-specific candidates come from one prompt per title that contains that title's reports, and the model merges similar reports into one candidate. Generic candidates come from a single prompt that combines a subset of the mined reports of all ten titles. For game-specific properties, which are adapted to a particular title's setting and mechanics, the prompt additionally asks for check questions that reference domain-appropriate objects (\eg ``stagecoach'' rather than ``vehicle'' for Red Dead Redemption~2). Table~\ref{tab:sample-mrs} shows representative examples.

The output is a set of candidate properties, substantially larger than the final catalog since it contains duplicates, overly narrow patterns, and properties whose violations may not be observable from video alone.

\begin{table}[t!]
\caption{Representative game-specific properties (5 of \ngamespecific{}).}\label{tab:sample-mrs}

\centering\footnotesize
\begin{tabular}{llp{5cm}}
\toprule
\textbf{ID} & \textbf{Game} & \textbf{Check question} \\
\midrule
CP-002 & Cyberpunk & Does an NPC walk through a closed door or stand inside furniture? \\
RDR-001 & RDR2 & Is a rider catapulted unnaturally high off a horse? \\
FC-003 & Far Cry 5 & Is a dead body twitching or moving in ways a corpse should not? \\
SK-002 & Skyrim & Is the player character or an object rising vertically into the sky?\\
JC-001 & Just Cause 3 & Is a vehicle catapulted an extreme distance by a small explosion? \\
\bottomrule
\end{tabular}

\end{table}

\subsubsection{Step 3: Manual Revision and Negotiated Agreement}\label{sec:phase3} 

Two authors independently reviewed every LLM-generated candidate property. Each candidate was assessed on whether (1)~its violation describes a pattern detectable from the video clip alone, without access to game state~\cite{barr2015oracle} (a few retained properties reference sound cues tied to visible events, \eg{} missing sounds for on-screen explosions); (2)~it applies broadly enough across games or genres to justify inclusion (for generic properties); and (3)~it can distinguish bugs from intentional design choices. Disagreements were resolved through a \emph{negotiated agreement} process~\cite{campbell2013coding,saldana2021coding}, in which reviewers discussed each case until reaching consensus on whether to retain, revise, or discard the property.

Starting from the validated set, we merge redundant properties into more general ones. For example, ``car through wall'', ``NPC in floor'', and ``hand through table'' are merged into a single \emph{``clipping through solid geometry''} property. This reduces prompt length, which is important because the full checklist is injected into the model's context window alongside video clips. The output is a validated catalog of \ngeneric{} generic and \ngamespecific{} game-specific properties. These counts denote final, de-duplicated catalog entries (each a distinct check question), not raw LLM candidates or property categories.

\subsection{Bug Detection}\label{sec:phase-detection}

The Bug Detection phase takes a gameplay video clip and a property checklist (generic or game-specific) as input and includes the checklist in the VLM prompt. For each clip, the VLM generates a structured report. The report states whether a bug is detected and describes the anomaly, and its reasoning can cite the ID of the violated property. It has two steps: prompt construction (\textsection~\ref{sec:phase4}) and VLM inference (\textsection~\ref{sec:phase5}).

\subsubsection{Step 4: Prompt Construction}
\label{sec:phase4}
\label{sec:prompts}

For each game, \tname{} assembles a prompt containing either the generic checklist or the title's game-specific checklist. Each property entry is rendered as \texttt{ID (name): check question}, with instructions that ask the VLM to systematically scan the video against each property and report any violation or any other clearly abnormal visual behavior. The prompt also includes a conservative bias: if the observed behavior is ambiguous and could reasonably be normal gameplay, the model should treat it as no glitch. The prompt enforces a JSON output schema (\texttt{reasoning}, \texttt{glitch\_\allowbreak detected}, \texttt{description\_\allowbreak of\_\allowbreak glitch}) shared with the baseline condition (Section~\ref{sec:techniques}) to enable fair comparison.

\subsubsection{Step 5: VLM Inference} 
\label{sec:phase5}

\tname{} provides the gameplay clip and the prompt from Step~4 (\textsection~\ref{sec:phase4}) to the VLM, which returns a JSON object containing its reasoning, a bug verdict, and a natural-language description of the anomaly. The reasoning may cite the ID of the violated property. 

\section{Objects and Evaluation Framework}\label{sec:evaluation}
\subsection{Objects}

\subsubsection{Titles}
\label{sec:game-titles}
We target open-world games because they (1)~exhibit a wide variety of visual and physics bugs due to complex physics engines and large environments, (2)~represent commercially significant titles with large
player bases, and (3)~have active gaming community platforms where players
report bugs, providing raw material for property mining (\textsection~\ref{sec:mr-mining}). Our \ngames{} games span six engines (RAGE, REDengine~3/4, Dunia, Creation, Avalanche, Disrupt), five publishers, and release years from 2011 to 2020. The games are
Cyberpunk~2077~\cite{game-cyberpunk2077},
Fallout~4~\cite{game-fallout4},
Fallout~76~\cite{game-fallout76},
Far~Cry~5~\cite{game-farcry5},
Grand~Theft~Auto~V~\cite{game-gtav},
Just~Cause~3~\cite{game-justcause3},
Red~Dead~Redemption~2~\cite{game-rdr2},
The~Elder~Scrolls~V:~Skyrim~\cite{game-skyrim},
The~Witcher~3:~Wild~Hunt~\cite{game-witcher3}, and
Watch~Dogs~2~\cite{game-watchdogs2}. 

\subsubsection{Visual Properties}
\label{sec:mr-taxonomy}

Table~\ref{tab:mr-catalog} summarizes the \nmrs{} mined properties (\textsection~\ref{sec:mr-mining}), organized into two tiers: \emph{Generic properties} and \emph{Game-specific properties}.

\emph{Generic properties} (\textbf{\ngeneric{}} properties) encode properties expected to hold in any game; we organize them into 12 categories (Table~\ref{tab:generic-categories}). The five largest categories are vehicle, character animation, character physics, environment physics, and collision, reflecting the most commonly reported visual bug types in open-world games.

\emph{Game-specific properties} (\textbf{\ngamespecific{}} properties across \ngames{} titles) refine generic patterns with domain-specific terminology and context (Table~\ref{tab:game-specific-counts}). For instance, generic GP-011 (``Vehicle floating or flying'') becomes RDR-004 (``Stagecoach or carriage launched into sky''), where the specificity of ``stagecoach'' is meant to help the VLM recognize the anomaly in a Western setting.

Titles built on the same engine share many violation types. Table~\ref{tab:engine-transfer} groups the game-specific properties by engine. It covers the three engines with two or more titles in our study. Each cell counts how many of an engine's titles include a property of that type. Four types recur in almost every title on these engines: disproportionate launch, floating mid-air, clipping through geometry, and stuck animation. Each maps to one or two generic properties. The launch pattern, for example, appears as FO-003, SK-001, and F76-009 on Creation, and as CP-003 and W3-001 on REDengine. The generic tier abstracts these recurring patterns across engines.

The same violation types show up across many titles. We mined each title's reports on its own, so this overlap is not an artifact of shared data. The evaluation clips are also separate from the mined reports (\textsection~\ref{sec:dataset}). The recurrence therefore suggests that the catalog captures regular patterns of physics-engine games, not memorized defects. This is consistent with the generic-only setting~($\tname_{g}$) improving recall for all four open-weight models, even though it does not provide title-specific knowledge (\textsection~\ref{sec:rq1}).

\begin{table}[t]
\caption{\label{tab:mr-catalog}Catalog of Properties}

\centering\footnotesize
\captionsetup{position=top} 
\subfloat[Generic properties by category.\label{tab:generic-categories}]{%
\begin{minipage}{\linewidth}
\centering
\setlength{\tabcolsep}{4.5pt}
\begin{tabularx}{\linewidth}{@{}lr>{\raggedright\arraybackslash}X@{}}
\toprule
\textbf{Category} & \textbf{\#} & \textbf{Example properties} \\
\midrule
Vehicle               & 5 & Vehicle floating or flying \\
Character animation   & 4 & T-pose or default rig pose \\
Character physics     & 4 & Floating or stuck mid-air \\
Environment physics   & 4 & Objects vibrating or jittering \\
Collision             & 4 & Clipping through solid geometry \\
Rendering             & 3 & Invisible objects being interacted with \\
Projectiles            & 2 & Projectile frozen in air \\
UI                    & 2 & UI state inconsistent with world \\
Character model       & 1 & Missing or distorted body parts \\
Camera                & 1 & Camera inside geometry \\
Object                & 1 & Duplicating or multiplying objects \\
Audio                 & 1 & Missing or mismatched sounds \\

\midrule
\textbf{Total}        & \textbf{32} & \\
\bottomrule
\end{tabularx}

\end{minipage}}
\par

\subfloat[Game-specific properties (\#) and buggy clips (Clips) by title.\label{tab:game-specific-counts}\label{tab:dataset-sources}]{%
\begin{minipage}{\linewidth}
\centering\footnotesize
\setlength{\tabcolsep}{3pt}
\begin{tabularx}{\linewidth}{@{}llrr>{\raggedright\arraybackslash}X@{}}
\toprule
\textbf{Game} & \textbf{Engine} & \textbf{Clips} & \textbf{\#} & \textbf{Example property} \\
\midrule
Cyberpunk 2077 & REDeng.~4   & 19 & 16 & NPC despawns visibly in view \\
Watch Dogs 2   & Disrupt     & 15 & 15 & Vehicle launched from collision \\
Fallout 76     & Creation    & 15 & 14 & Corpse floats in mid-air \\
RDR2           & RAGE        & 19 & 13 & Rider launched off horse \\
Fallout 4      & Creation    & 11 & 12 & Creature launched into sky \\
GTA V          & RAGE        & 14 & 12 & Character limbs twitch while walking \\
Far Cry 5      & Dunia       & 12 & 11 & Corpse animation anomaly \\
Witcher 3      & REDeng.~3   & 10 & 10 & Horse slides without leg animation \\
Skyrim         & Creation    & 10 &  9 & Corpse clips through geometry \\
Just Cause 3   & Avalanche   & 10 &  8 & Structure spins uncontrollably \\
\midrule
\textbf{Total} & & \textbf{\nbuggy} & \textbf{\ngamespecific} & \\

\bottomrule
\end{tabularx}
\end{minipage}}

\end{table}

\subsubsection{VLMs}
\label{sec:vlms}

We evaluate seven VLMs. Three proprietary models accept video natively. We access \geminithreepro{}~(\gthreepro) via OpenRouter, and \geminipro{}~(\gpro) and \geminiflash{}~(\gflash) via the native Google API. Four self-hosted open-weight models receive sampled frames: InternVL3-78B~(\iSeventyEightB), InternVL3-8B~(\iEightB), Qwen2.5-VL-32B~(\qThirtyTwoB), and Qwen2.5-VL-7B~(\qSevenB). We selected models that vary in architecture and access (proprietary vs.\ open-weight), scale (7B to 78B parameters), and input modality (native video vs.\ sampled
frames), enabling us to evaluate \tname on a variety of architectures and scales. Following prior work on VLM-based game analysis~\cite{videogameqabench2025}, we provide open-weight models with uniformly sampled frames. We sample frames at 2\,fps and resize them to a maximum dimension of 1280 pixels. When a clip at 2\,fps yields more frames than the model budget, we uniformly subsample to the cap so that frames remain evenly spaced across the full clip duration. All open-weight models are capped at 25 frames per clip. For a given clip, the baseline and both \tname prompts receive the same frames.

\begin{table}[t]
\caption{Recurring property types across engines with $\ge\!2$ titles.}

\label{tab:engine-transfer}

\centering\footnotesize
\setlength{\tabcolsep}{3.5pt}
\begin{tabular}{llccc}
\toprule
\textbf{Property type} & \textbf{Generic} & \textbf{Creation} & \textbf{RAGE} & \textbf{REDeng.} \\
 & & \scriptsize(3) & \scriptsize(2) & \scriptsize(2) \\
\midrule
Disproportionate launch    & GP-007    & 3 & 2 & 2 \\
Floating mid-air           & GP-003/11 & 3 & 2 & 2 \\
Clipping through geometry  & GP-005    & 3 & 2 & 2 \\
Stuck/mismatched animation & GP-001/2  & 2 & 2 & 2 \\
Object self-motion         & GP-017/32 & 3 & 0 & 2 \\
Limb/body distortion       & GP-006    & 3 & 1 & 1 \\
\bottomrule
\end{tabular}

\end{table}

All models use temperature~0 to maximize determinism. Open-weight models were served on a shared cluster using vLLM~\cite{kwon2023efficient}: InternVL3-78B ran on 4$\times$NVIDIA H200 GPUs and InternVL3-8B on a single H200 GPU, while Qwen2.5-VL-32B ran on 4$\times$NVIDIA A100 80\,GB GPUs and Qwen2.5-VL-7B on a single A100. 




\subsubsection{Dataset}
\label{sec:dataset}

We build on GameBugDescriptions~\cite{taesiri2022large}, which selects clips of eight titles from GamePhysics~\cite{taesiri2022clip} that show real bugs and adds human-written descriptions; it links to the Reddit videos, and we use the 105 of its 167 clips that were still online. We added 15 buggy clips each for Watch~Dogs~2 and Fallout~76 from Reddit-hosted community videos. For all ten titles, we collected a matched number of clean clips by sampling gameplay and no-commentary walkthrough videos from YouTube. The dataset is balanced with the same number of buggy and clean videos for each game. Each buggy clip has one or two human-annotated ground-truth descriptions of its bug (two for most clips); the semantic matcher accepts a match with either (\textsection~\ref{sec:semantic-matcher}). Table~\ref{tab:dataset-sources} shows a summary.

Importantly, the evaluation clips are separate from the community posts used for property mining (\textsection~\ref{sec:mr-mining}). Clean clips were collected separately to enable false-positive analysis. An automated script searched YouTube for ``no commentary'' gameplay walkthroughs with negative keywords (\eg \texttt{-glitch -bug -fail}), downloading random segments similar in length to the buggy clips. Each clip was annotated with the same JSON schema, with bug type set to ``no bug''. Two authors then independently reviewed every clip, excluding any containing ambiguous behavior, staged scenes, or non-gameplay footage.

\subsubsection{Techniques}\label{sec:techniques}

We evaluate three configurations that differ in the amount of domain knowledge 
provided to the VLM. The baseline prompts the VLM to analyze gameplay 
footage with no guidance from properties. $\tname_{g}$ augments the prompt with 32 physics-grounded generic properties intended for any game. $\tname_{s}$ augments the prompt with a game-specific checklist tailored to the game under test.

The baseline reflects the approach used in VideoGameQA-Bench~\cite{videogameqabench2025}, which shares the same operating assumptions as \tname{}:~(1)~it requires no training data,~(2)~it needs no game-engine access, and~(3)~it produces natural-language bug descriptions. Other existing approaches operate under fundamentally different
assumptions. Learning-based detectors~\cite{ling2020deep,azizi2024astrobug} require labeled training data, and Inspector~\cite{liu2022inspector} requires an RL agent to drive the game. Neither they nor CLIP-based retrieval~\cite{taesiri2022clip} produces natural-language bug descriptions.

We use two prompts, one for the baseline and one for $\tname_{g}$ and $\tname_{s}$, with the same JSON output schema: \texttt{reasoning}, \texttt{glitch\_\allowbreak detected}, and \texttt{description\_\allowbreak of\_\allowbreak glitch}. The baseline prompt provides only the game name and asks the model whether the clip contains a visible bug, instructing it to be conservative: if the observed behavior is ambiguous and could reasonably be normal gameplay, it should treat it as no glitch. This framing follows the glitch-detection protocol of VideoGameQA-Bench~\cite{videogameqabench2025}; the game name and the conservativeness instruction are our additions, applied identically to the property-augmented conditions for a fair comparison. The property-augmented prompt adds either the generic checklist~($\tname_{g}$) or the game-specific checklist of the game under test~($\tname_{s}$), with the same conservative instruction. The full prompts are in the replication package.

\vspace{-4pt}

\subsection{Evaluation Framework}\label{sec:eval-framework}

Prior work scores glitch detection with binary labels or judges explanations separately from the detection metrics~\cite{glitchbench2024,videogameqabench2025}. Yet, unfaithful explanations can mask deficiencies in model reasoning~\cite{DeYoung2020ERASER}: a correct label with an incorrect explanation does not show that the model found the bug.

\subsubsection{Task-aligned (description-aware) evaluation method}\label{task-aligned-eval}

Because VLMs frequently hallucinate incorrect descriptions~\cite{Wu2025GenerateButVerify,rohrbach2019objecthallucinationimagecaptioning}, label-only metrics overestimate real performance. We therefore propose a
task-aligned evaluation method that incorporates both the bug label and the
bug description.

A prediction counts as TP only when the bug label is correct \emph{and} the description matches the ground truth. Wrong-description predictions are counted as FN for buggy clips and FP for clean clips, penalizing hallucinations; a clean clip reported as bug-free is a TN. False negatives thus come from two sources: missed clips and clips with incorrect descriptions. A misdescribed report follows the standard multi-class convention: it is a false negative for the ground-truth bug and an incorrect report for precision purposes; no prediction is counted as two errors within a single metric.

\subsubsection{Semantic matcher}\label{sec:semantic-matcher}
To automate evaluation at scale, we use Claude Sonnet~4~\cite{anthropic2025claude} as a semantic matcher. The matcher receives the VLM's description and the ground-truth annotation and returns a binary match/no-match judgment on whether both refer to the same core anomaly. Its prompt (in the replication package) asks whether the VLM description and either ground-truth description refer to the same glitch, judging what went wrong rather than wording; partial overlap (same object, different bug) is a mismatch. LLMs judge such semantic equivalence reliably~\cite{zheng2024judging,gu2024survey}. We chose a judge from a different vendor than the evaluated VLMs to avoid self-enhancement bias~\cite{zheng2024judging}.

To assess the reliability of the matcher, two authors independently labeled a stratified random sample of 350 matcher decisions drawn from all seven models and three conditions, more than the minimum that Cochran's formula~\cite{cochran1977sampling} requires at 95\% confidence and $\pm$5\% margin of error ($n_0 = {1.96^2 \cdot 0.5 \cdot 0.5/0.05^2} \approx 385$, corrected for $N = 1{,}158$ total decisions to $n = \lceil n_0 / (1 + (n_0-1)/N) \rceil = 290$). Inter-rater agreement reached Cohen's $\kappa = 0.97$, and agreement between each author and the matcher was $\kappa = 0.85$ and $\kappa = 0.87$, respectively, indicating almost perfect reliability~\cite{landis1977measurement}. Agreement was lower for \geminithreepro{} ($\kappa = 0.77$), where 7 of the 10 disagreements were matches the matcher rejected, so its reported recall is, if anything, conservative.

\subsubsection{Metrics} 
\label{sec:metrics_4.2.2}
We consider the following metrics. Recall ($=\text{TP}/(\text{TP}+\text{FN})$) is the percentage of buggy clips correctly identified \emph{and described}. Precision ($=\text{TP}/(\text{TP}+\text{FP}+\text{FN}_{\text{wrong}})$) is the percentage of \emph{all} bug reports whose description matches the ground truth, where $\text{FN}_{\text{wrong}}$ counts buggy clips flagged with a wrong description (\textsection~\ref{task-aligned-eval}): a report counts against precision both when it flags a clean clip and when it misdescribes a real bug. F1 is the harmonic mean of precision and recall. False Positive Rate ($\text{FPR}=\text{FP}/(\text{FP}+\text{TN})$) is the fraction of clean clips flagged as buggy.

\vspace{-4pt}

\section{Results}\label{sec:results}

\subsection{RQ1: \rqone}
\label{sec:rq1}

Table~\ref{tab:main-results} compares bug detection performance across seven VLMs (\textsection~\ref{sec:vlms}) and three techniques: the baseline prompt, $\tname_{g}$, and $\tname_{s}$~(\textsection~\ref{sec:techniques}). The columns report measurements for the metrics defined in Section~\ref{sec:metrics_4.2.2}. Rows ``$\Delta$ vs Baseline'' quantify the effect of property augmentation on performance compared to the baseline.  These values represent raw changes for numeric columns and percentage-point (pp) changes for rate-based metrics, with improvements in green and degradations in red.

\begin{table}[!t]
\caption{\label{tab:main-results}Comparison across seven VLMs. $\Delta$ rows show count changes and percentage-point changes for rates.}
\centering
\footnotesize
\setlength{\tabcolsep}{1.5pt}

\renewcommand{\pp}{}

\begin{tabular*}{\columnwidth}{@{}@{\extracolsep{\fill}}ll rrrr rrrr@{}}
\toprule
\textbf{Model} & \textbf{Approach}
& \textbf{TP} & \textbf{FN} & \textbf{FP} & \textbf{TN}
& \textbf{Rec.} & \textbf{Prec.} & \textbf{F1} & \textbf{FPR} \\
\midrule

\multirow{5}{*}{G3-Pro}
  & Baseline
  & 69 & 66 & 48 & 87 & 51.1\% & 40.4\% & 45.1\% & 35.6\% \\
  & $\tname_{g}$
  & 62 & 73 & 58 & 77 & 45.9\% & 33.2\% & 38.5\% & 43.0\% \\
  & $\Delta$ vs Baseline
  & \down{$-$7} & \badUp{7} & \badUp{10} & \down{$-$10}
  & \down{$-$5.2\pp} & \down{$-$7.2\pp}
  & \down{$-$6.6\pp} & \badUp{7.4\pp} \\
  & $\tname_{s}$
  & 89 & 46 & 39 & 96 & 65.9\% & 54.6\% & 59.7\% & 28.9\% \\
  & $\Delta$ vs Baseline
  & \up{20} & \goodDown{$-$20} & \goodDown{$-$9} & \up{9}
  & \up{14.8\pp} & \up{14.3\pp}
  & \up{14.6\pp} & \goodDown{$-$6.7\pp} \\
\midrule

\multirow{5}{*}{G-Pro}
  & Baseline
  & 43 & 92 & 10 & 125 & 31.9\% & 43.9\% & 36.9\% & 7.4\% \\
  & $\tname_{g}$
  & 42 & 93 & 14 & 121 & 31.1\% & 38.9\% & 34.6\% & 10.4\% \\
  & $\Delta$ vs Baseline
  & \down{$-$1} & \badUp{1} & \badUp{4} & \down{$-$4}
  & \down{$-$0.7\pp} & \down{$-$5.0\pp}
  & \down{$-$2.3\pp} & \badUp{3.0\pp} \\
  & $\tname_{s}$
  & 56 & 79 & 8 & 127 & 41.5\% & 51.9\% & 46.1\% & 5.9\% \\
  & $\Delta$ vs Baseline
  & \up{13} & \goodDown{$-$13} & \goodDown{$-$2} & \up{2}
  & \up{9.6\pp} & \up{8.0\pp}
  & \up{9.2\pp} & \goodDown{$-$1.5\pp} \\
\midrule

\multirow{5}{*}{G-Flash}
  & Baseline
  & 35 & 100 & 17 & 118 & 25.9\% & 35.4\% & 29.9\% & 12.6\% \\
  & $\tname_{g}$
  & 35 & 100 & 40 & 95 & 25.9\% & 27.6\% & 26.7\% & 29.6\% \\
  & $\Delta$ vs Baseline
  & 0 & 0 & \badUp{23} & \down{$-$23}
  & 0.0\pp & \down{$-$7.8\pp}
  & \down{$-$3.2\pp} & \badUp{17.0\pp} \\
  & $\tname_{s}$
  & 54 & 81 & 16 & 119 & 40.0\% & 52.9\% & 45.6\% & 11.9\% \\
  & $\Delta$ vs Baseline
  & \up{19} & \goodDown{$-$19} & \goodDown{$-$1} & \up{1}
  & \up{14.1\pp} & \up{17.6\pp}
  & \up{15.7\pp} & \goodDown{$-$0.7\pp} \\
\specialrule{1.4pt}{2pt}{2pt}

\multirow{5}{*}{I-78B}
  & Baseline
  & 5 & 130 & 1 & 134 & 3.7\% & 41.7\% & 6.8\% & 0.7\% \\
  & $\tname_{g}$
  & 14 & 121 & 3 & 132 & 10.4\% & 43.8\% & 16.8\% & 2.2\% \\
  & $\Delta$ vs Baseline
  & \up{9} & \goodDown{$-$9} & \badUp{2} & \down{$-$2}
  & \up{6.7\pp} & \up{2.1\pp}
  & \up{10.0\pp} & \badUp{1.5\pp} \\
  & $\tname_{s}$
  & 25 & 110 & 0 & 135 & 18.5\% & 65.8\% & 28.9\% & 0.0\% \\
  & $\Delta$ vs Baseline
  & \up{20} & \goodDown{$-$20} & \goodDown{$-$1} & \up{1}
  & \up{14.8\pp} & \up{24.1\pp}
  & \up{22.1\pp} & \goodDown{$-$0.7\pp} \\
\midrule

\multirow{5}{*}{I-8B}
  & Baseline
  & 2 & 133 & 2 & 133 & 1.5\% & 28.6\% & 2.8\% & 1.5\% \\
  & $\tname_{g}$
  & 7 & 128 & 4 & 131 & 5.2\% & 29.2\% & 8.8\% & 3.0\% \\
  & $\Delta$ vs Baseline
  & \up{5} & \goodDown{$-$5} & \badUp{2} & \down{$-$2}
  & \up{3.7\pp} & \up{0.6\pp}
  & \up{6.0\pp} & \badUp{1.5\pp} \\
  & $\tname_{s}$
  & 9 & 126 & 1 & 134 & 6.7\% & 50.0\% & 11.8\% & 0.7\% \\
  & $\Delta$ vs Baseline
  & \up{7} & \goodDown{$-$7} & \goodDown{$-$1} & \up{1}
  & \up{5.2\pp} & \up{21.4\pp}
  & \up{8.9\pp} & \goodDown{$-$0.7\pp} \\
\midrule

\multirow{5}{*}{Q-32B}
  & Baseline
  & 9 & 126 & 0 & 135 & 6.7\% & 40.9\% & 11.5\% & 0.0\% \\
  & $\tname_{g}$
  & 14 & 121 & 0 & 135 & 10.4\% & 50.0\% & 17.2\% & 0.0\% \\
  & $\Delta$ vs Baseline
  & \up{5} & \goodDown{$-$5} & 0 & 0
  & \up{3.7\pp} & \up{9.1\pp}
  & \up{5.7\pp} & 0.0\pp \\
  & $\tname_{s}$
  & 21 & 114 & 0 & 135 & 15.6\% & 67.7\% & 25.3\% & 0.0\% \\
  & $\Delta$ vs Baseline
  & \up{12} & \goodDown{$-$12} & 0 & 0
  & \up{8.9\pp} & \up{26.8\pp}
  & \up{13.8\pp} & 0.0\pp \\
\midrule

\multirow{5}{*}{Q-7B}
  & Baseline
  & 0 & 135 & 0 & 135 & 0.0\% & 0.0\% & 0.0\% & 0.0\% \\
  & $\tname_{g}$
  & 7 & 128 & 2 & 133 & 5.2\% & 33.3\% & 9.0\% & 1.5\% \\
  & $\Delta$ vs Baseline
  & \up{7} & \goodDown{$-$7} & \badUp{2} & \down{$-$2}
  & \up{5.2\pp} & \up{33.3\pp}
  & \up{9.0\pp} & \badUp{1.5\pp} \\
  & $\tname_{s}$
  & 12 & 123 & 2 & 133 & 8.9\% & 52.2\% & 15.2\% & 1.5\% \\
  & $\Delta$ vs Baseline
  & \up{12} & \goodDown{$-$12} & \badUp{2} & \down{$-$2}
  & \up{8.9\pp} & \up{52.2\pp}
  & \up{15.2\pp} & \badUp{1.5\pp} \\
\bottomrule
\end{tabular*}
\end{table}

Overall, we find that $\tname_{s}$ consistently improves recall across all seven models, with gains ranging from +{5.2\pp}~(\iEightB) to +{14.8\pp}, the latter shared by \iSeventyEightB{} and the strongest model, \geminithreepro{} (51.1\% to 65.9\%). While $\tname_g$ improves recall over the baseline for open-weight models (+3.7 to +6.7\pp), it comes at the cost of higher false positive rates for six of seven models. The effect is most obvious on proprietary models: Gemini~2.5~Flash's FPR rises from 12.6\% to 29.6\%, and its precision drops from 35.4\% to 27.6\%, while Gemini~2.5~Pro's FPR rises from 7.4\% to 10.4\% alongside a marginal recall loss ($-$0.7\pp). \geminithreepro{}, despite its much stronger baseline, loses the most recall and F1 under generic properties: recall drops by 5.2\pp{} (51.1\% to 45.9\%) and F1 by 6.6\pp{}. The sharper precision drop for \geminiflash{} suggests a higher sensitivity to broad trigger signals: without game-specific calibration, generic properties introduce ambiguous patterns that inflate false positives. 

In contrast, $\tname_s$ improves recall \emph{and} precision for all seven models, showing that the title-specific prompt better controls incorrect reports than the generic one. McNemar's test shows significant recall gains for each model ($p \leq 0.039$, uncorrected), and a sign test confirms that the improvement across all seven models is consistent ($p=0.016$). The remainder of this section focuses on $\tname_s$ unless otherwise noted.

\begin{table}[t]
\caption{Shift in detection outcomes under $\tname_s$, property-ID citations in improved clips, and sources of false negatives.}\label{tab:transitions}\label{tab:mr-citation-summary}\label{tab:fn-sources}

\centering\footnotesize
\setlength{\tabcolsep}{3pt}
\begin{tabular}{@{}lrrr|rrrr@{}}
\toprule
& \textbf{\gthreepro} & \textbf{\gpro} & \textbf{\gflash} & \textbf{\iSeventyEightB} & \textbf{\iEightB} & \textbf{\qThirtyTwoB} & \textbf{\qSevenB} \\
\midrule
Stayed TP     & 60 & 34 & 25 &  4 & 1 & 5 & 0 \\
Improved      & 29 & 22 & 29 & 21 & 8 & 16 & 12 \\
Regressed     &  9 &  9 & 10 &  1 & 1 & 4 & 0 \\
Stayed FN     & 37 & 70 & 71 & 109 & 125 & 110 & 123 \\
\midrule
\textbf{Net}  & \textbf{\up{20}} & \textbf{\up{13}} & \textbf{\up{19}} & \textbf{\up{20}} & \textbf{\up{7}} & \textbf{\up{12}} & \textbf{\up{12}} \\
\midrule
Cite ID & 29 & 22 & 29 & 20 & 5 & 16 & 6 \\
Cite rate & 100\% & 100\% & 100\% & 95\% & 63\% & 100\% & 50\% \\
\midrule
Missed entirely & 11 & 35 & 49 & 97 & 118 & 104 & 114 \\
Wrong description & 35 & 44 & 32 & 13 & 8 & 10 & 9 \\
\textbf{Total FN} & \textbf{46} & \textbf{79} & \textbf{81} & \textbf{110} & \textbf{126} & \textbf{114} & \textbf{123} \\
\bottomrule
\end{tabular}

\end{table}

\begin{table*}[t]

\caption{Per-game recall (\%): baseline (\textbf{Base}) vs.\ $\tname_{s}$ (\textbf{+Prop}). Bold = improvement; italic = regression; plain = no change.}
\label{tab:per-game}
\centering\footnotesize
 \renewcommand{\upv}[1]{\textbf{\textcolor{green!60!black}{#1}}}\renewcommand{\down}[1]{\textit{\textcolor{red!70!black}{#1}}}
\setlength{\tabcolsep}{3.5pt}

\begin{tabular*}{\textwidth}{@{\extracolsep{\fill}}lr rr rr rr | rr rr rr rr@{}}
\toprule
& & \multicolumn{2}{c}{\textbf{\gthreepro}} & \multicolumn{2}{c}{\textbf{\gpro}} & \multicolumn{2}{c}{\textbf{\gflash}} & \multicolumn{2}{c}{\textbf{\iSeventyEightB}} & \multicolumn{2}{c}{\textbf{\iEightB}} & \multicolumn{2}{c}{\textbf{\qThirtyTwoB}} & \multicolumn{2}{c}{\textbf{\qSevenB}} \\
\cmidrule(lr){3-4}\cmidrule(lr){5-6}\cmidrule(lr){7-8}\cmidrule(lr){9-10}\cmidrule(lr){11-12}\cmidrule(lr){13-14}\cmidrule(lr){15-16}
\textbf{Game} & $n$ & \textbf{Base} & \textbf{+Prop} & \textbf{Base} & \textbf{+Prop} & \textbf{Base} & \textbf{+Prop} & \textbf{Base} & \textbf{+Prop} & \textbf{Base} & \textbf{+Prop} & \textbf{Base} & \textbf{+Prop} & \textbf{Base} & \textbf{+Prop} \\
\midrule
Cyberpunk 2077 & 19 & 52.6 & \upv{63.2}   & 21.1 & \upv{36.8}    & 36.8 & \upv{42.1} &  0.0 & \upv{10.5} & 5.3 & 5.3        & 0.0 & \upv{5.3}  & 0.0 & \upv{5.3}  \\
Fallout 4      & 11 & 45.5 & \upv{63.6}   & 54.5 & \upv{63.6}    & 36.4 & \upv{54.5} &  0.0 & \upv{27.3} & 0.0 & \upv{9.1}   & 9.1 & \upv{27.3} & 0.0 & 0.0       \\
Far Cry 5      & 12 & 50.0 & \upv{75.0}   & 25.0 & \upv{58.3}    & 33.3 & \upv{50.0} &  8.3 & \upv{41.7} & 0.0 & \upv{25.0}  & 16.7 & \upv{41.7} & 0.0 & \upv{16.7} \\
GTA V          & 14 & 35.7 & \upv{64.3}   & 21.4 & \down{14.3}  &  7.1 & \upv{21.4} &  7.1 & \upv{14.3} & 7.1 & 7.1        & 7.1 & 7.1       & 0.0 & \upv{7.1}  \\
Just Cause 3   & 10 & 70.0 & 70.0        & 30.0 & \upv{50.0}    & 10.0 & \upv{90.0} &  0.0 & \upv{40.0} & 0.0 & \upv{10.0}  & 0.0 & \upv{10.0} & 0.0 & \upv{10.0} \\
RDR2           & 19 & 52.6 & \upv{63.2}   & 57.9 & \down{31.6}  & 31.6 & \down{26.3} & 5.3 & \upv{10.5} & 0.0 & 0.0       & 15.8 & 15.8     & 0.0 & \upv{10.5} \\
Skyrim         & 10 & 50.0 & \upv{80.0}   & 50.0 & \upv{70.0}    & 30.0 & \upv{60.0} & 10.0 & \upv{30.0} & 0.0 & \upv{10.0}  & 0.0 & \upv{10.0} & 0.0 & \upv{10.0} \\
Witcher 3      & 10 & 40.0 & \upv{60.0}   & 30.0 & 30.0         & 20.0 & \down{10.0} & 10.0 & 10.0    & 0.0 & \upv{10.0}  & 0.0 & \upv{10.0} & 0.0 & \upv{10.0} \\
Fallout 76     & 15 & 60.0 & \down{46.7} & 20.0 & \upv{40.0}    & 20.0 & \upv{26.7} &  0.0 & \upv{13.3} & 0.0 & 0.0       & 13.3 & 13.3     & 0.0 & \upv{13.3} \\
Watch Dogs 2   & 15 & 53.3 & \upv{80.0}   & 13.3 & \upv{40.0}    & 26.7 & \upv{40.0} &  0.0 & \upv{6.7}  & 0.0 & 0.0       &  0.0 & \upv{20.0} & 0.0 & \upv{6.7}  \\
\bottomrule
\end{tabular*}

\end{table*}

\subsubsection{Impact on Precision}

Game-specific properties improve precision on all seven models, including the strongest one: \gthreepro{} rises from 40.4\% to 54.6\%. Among the proprietary models, the largest gain is on \gflash{}, which jumps from 35.4\% to 52.9\%. Without properties, 64.6\% of its bug reports are incorrect, describing the wrong bug or flagging a clean clip. With properties, that fraction drops to 47.1\%. More broadly, 44--100\% of the buggy clips a model flags at baseline carry a wrong description, depending on the model; under $\tname_{s}$ this share drops to 28--47\%.

Among open-weight models, \qThirtyTwoB{} achieves the highest precision with properties (67.7\%), followed by \iSeventyEightB{} (65.8\%). For \iSeventyEightB{}, baseline precision is 41.7\% (5 of 12 positive predictions), rising to 65.8\% with 38 positive predictions under $\tname_{s}$; in absolute terms, correctly described bugs increase from 5 to~25. However, this partly reflects the conservative detection threshold: when the VLM flags a bug, it is usually correct. \qSevenB{} shows the most extreme shift, from 0\% precision at baseline (all 4 reports described the wrong bug) to 52.2\% with properties (12 of 23 reports). Open-weight baseline precision rests on few reports (4--22 per model), so these precision deltas carry wide uncertainty.

\subsubsection{Impact on Model Performance}
When analyzing the performance of models, we note that Qwen2.5-VL-7B achieves 0\% baseline recall (\ie, it cannot detect a single bug without properties), yet properties enable 12 correct detections (8.9\%), showing that properties can unlock detection capability entirely absent without structured guidance.
The \emph{false positive rate decreases} for all three Gemini models (e.g., G3-Pro from 35.6\% to 28.9\%, G-Pro from 7.4\% to 5.9\%), and all four open-weight models maintain near-zero FPR (0.0--1.5\%). This suggests that structured checklist reasoning helps distinguish real anomalies from ambiguous visuals.
A large gap persists between proprietary and open-weight models. 
The best open-weight model, \iSeventyEightB{}, reaches roughly half the
recall of \gflash{} (18.5\% vs.\ 40.0\%), even though it is the
largest open-weight model evaluated. This gap may partly reflect native video input versus at most 25 sampled frames~(\textsection~\ref{sec:vlms}), although the models also differ in capability. Within each open-weight model family, the larger model performs better:
\iSeventyEightB{} outperforms \iEightB{} (18.5\% vs.\ 6.7\%), and
\qThirtyTwoB{} outperforms \qSevenB{} (15.6\% vs.\ 8.9\%).

\subsubsection{Analysis of Results Change}

Table~\ref{tab:transitions} provides a clip-level breakdown of how property augmentation shifts detection outcomes across the \nbuggy{} buggy clips for all seven models, categorizing each clip as Stayed TP, Improved, Regressed, or Stayed FN. The net gain is the difference between improved and regressed clips. Property augmentation yields positive gains across every model, with at most 10 regressed clips per model (Gemini~2.5~Flash). For \gthreepro{}, game-specific guidance improves identification of the annotated defect on already flagged clips: 24 of its 29 recoveries change an unmatched description to a matched one. Yet the persistently large \emph{Stayed FN} counts (37--125 clips) indicate that many bugs remain undetected; Section~\ref{sec:rq4} analyzes why.

\subsubsection{Per-game Analysis}
\label{sec:per-game}
Table~\ref{tab:per-game} presents per-game recall on buggy clips across all seven models. Because each game contributes only 10--19 clips, a single clip shifts per-game recall by roughly 5--10\,pp, so the per-game figures below indicate \emph{where} properties help most rather than precise effect sizes. We find that property impact varies considerably by game and model. Just Cause~3 and Far Cry~5 see the largest average gains. On Just Cause~3, \gflash{} gains +{80\pp} (10\% to 90\%), \gpro{} gains +{20\pp} (30\% to 50\%), and \iSeventyEightB{} goes from 0\% to 40\%, while \geminithreepro{} stays at 70\%. This game's bugs involve extreme physics events (vehicle launches, explosions) that are well-captured by game-specific ``JC-*'' properties. Far Cry~5 and Skyrim are the only titles where every model improves under property augmentation.
In contrast, \gpro{} regresses on RDR2, from
57.9\% to 31.6\% ($-$26.3\pp). \gflash{}'s recall also regresses slightly (31.6\% to 26.3\%, $-$5.3\pp), and most open-weight models show minimal gains. \gflash{} also drops on Witcher~3 (20.0\% to 10.0\%, $-$10.0\pp). \geminithreepro{}'s only per-game regression (Fallout~76, $-$13.3\pp) follows the wrong-description pattern rather than lost perception: of its three regressed clips, two still flag an anomaly but describe a different one than the ground truth, one flips to ``no glitch,'' and one other clip improves, for a net loss of two. We discuss these regressions in Section~\ref{sec:regression}.
Open-weight models show sparse but consistent gains. \qSevenB{}, which detects zero bugs at baseline, achieves positive recall in 9 of 10 games with properties. \iSeventyEightB{} is the strongest open-weight model, reaching 40\% or above on Just Cause~3 (40\%) and Far Cry~5 (41.7\%), with Skyrim at 30\%.

\greybox{\textbf{\emph{Summary of RQ1:}}~ $\tname_{s}$ (i.e., game-specific property prompts) consistently improves recall across all seven models (+5.2--14.8\,pp) and improves precision on every model (50.0--67.7\% of reports correct, Table~\ref{tab:main-results}). The largest absolute gains are on \iSeventyEightB{} and \geminithreepro{} (both +14.8\,pp) and \gflash{} (+14.1\,pp), with the largest per-game gains on titles with extreme physics (Just~Cause~3, Far~Cry~5).
}

\vspace{-3pt}

\subsection{RQ2: \rqtwo}
\label{sec:rq2}

To better understand which properties contributed the most to improvements, we analyze the reasoning field of property-augmented responses for \emph{improved clips}, \ie, clips whose labels transitioned from FN (under the baseline) to TP (under $\tname_{s}$), as shown in Table~\ref{tab:mr-citation}.

\begin{table}[t]
\caption{Properties cited by four or more models in improved clips. \#~Models: VLMs (of~7) citing the property in at least one improved clip; Total: count across all VLMs.}
\label{tab:mr-citation}\label{tab:mr-cross-model}
\centering\footnotesize
\setlength{\tabcolsep}{3pt}
\begin{tabular*}{\columnwidth}{@{\extracolsep{\fill}}llrr@{}}
\toprule
\textbf{Property ID} & \textbf{Name} & \textbf{\#~Models} & \textbf{Total} \\
\midrule
FC-002  & Character launched into sky        & 7 & 11 \\
JC-001  & Vehicle launched by explosion      & 5 & 10 \\
FC-001  & Vehicle floating/shaking in air    & 5 & 5  \\
GTA-001 & Vehicle launched/floating in air   & 4 & 7  \\
JC-003  & Wreckage floats in air             & 4 & 7  \\
SK-001  & Creature launched into sky         & 4 & 6  \\
SK-002  & Player/object floats upward        & 4 & 6  \\
GTA-003 & Vehicle drives up vertical surface & 4 & 5  \\
W3-001  & Body launched after kill           & 4 & 4  \\
CP-003  & Vehicle launched/floating          & 4 & 4  \\
FC-003  & Corpse animation anomaly           & 4 & 4  \\
\bottomrule
\end{tabular*}
\end{table}

Table~\ref{tab:mr-citation-summary} shows how often improvement cases explicitly cite one of the property identifiers in their reasoning. Across all seven models, at least half of the improved clips explicitly cite a game-specific property ID. This indicates that the models use the properties when they recover a bug.
Table~\ref{tab:mr-cross-model} lists property IDs cited by four or more models. FC-002 (``Character launched into sky'') is the only property cited by all seven models, suggesting that extreme physics launches are both common and reliably detectable once the VLM is told to look for them. The dominance of Just Cause~3 and Far Cry~5 properties aligns with the per-game results (Section~\ref{sec:per-game}), where these games show the largest recall gains.

We find that larger models cite IDs more consistently: the three Gemini models and \qThirtyTwoB\ achieve 100\% citation rates and I-78B 95\%, while the 7B and 8B models cite IDs in only 50--63\% of improved clips. This gap may reflect two factors. 

First, a general priming effect may be at work, where the checklist directs the model's attention toward relevant anomaly patterns even without producing an explicit ID match. Second, smaller models may follow the output instructions less reliably and omit property IDs even when a checklist item guided the detection. Citation rate alone may therefore understate the influence of properties on smaller models.

Table~\ref{tab:mr-cross-model} lists effective \emph{individual} properties. To find effective \emph{classes}, we count, in the $\tname_g$ runs, the detections that cite at least one property of each category (Table~\ref{tab:generic-categories}), pooled over all seven models; 93\% of true positives cite a parseable property. Since a report can cite several categories, the category counts of the 181 true positives and 121 false alarms sum to 255 and 139. Table~\ref{tab:category-effectiveness} shows that detection is concentrated in a few classes: \emph{character-physics} and \emph{vehicle} properties account for 64\% of detection citations, and adding \emph{collision} reaches 80\% (63\% and 75\% in the 72 clips $\tname_g$ improves). Per property, character-physics is the standout class, with 3$\times$ the detections of the next multi-property classes, collision and vehicle (9.8 and 9.6). This is consistent, at the class level, with launch and floating patterns dominating. Effectiveness and \emph{precision} do not align. \emph{Collision} properties find many bugs but draw the largest share of false-positive citations (42\%, 58 of 139) against only 15\% of detection citations, which likely contributes to the precision drop of $\tname_g$ on proprietary models (Section~\ref{sec:rq1}), as do more wrong descriptions on buggy clips (\eg{} 54 to 67 for \gthreepro{}). Character-animation properties likewise draw more false alarms than detections (26 vs.\ 15), and the rendering, projectile, object, and audio classes are low-yield ($\le\!1$ detection per property).

\begin{table}[t]
\caption{Generic-property categories cited in the $\tname_g$ runs, pooled over all seven VLMs. Det./FA: detections and false alarms citing the category; D/P: detections per property. A report can cite several categories.}
\label{tab:category-effectiveness}

\centering\footnotesize
\renewcommand{\arraystretch}{0.9}
\begin{tabular*}{\columnwidth}{@{\extracolsep{\fill}}lrrrr@{}}
\toprule
\textbf{Category} & \textbf{\#Prop} & \textbf{Det.} & \textbf{FA} & \textbf{D/P} \\
\midrule
Character physics    & 4 & 116 & 25 & 29.0 \\
Vehicle              & 5 &  48 & 11 &  9.6 \\
Collision            & 4 &  39 & 58 &  9.8 \\
Character animation  & 4 &  15 & 26 &  3.8 \\
Environment physics  & 4 &  14 &  3 &  3.5 \\
Character model      & 1 &  10 &  8 & 10.0 \\
Camera               & 1 &   5 &  4 &  5.0 \\
UI                   & 2 &   4 &  0 &  2.0 \\
Rendering            & 3 &   3 &  2 &  1.0 \\
Projectile           & 2 &   1 &  0 &  0.5 \\
Object               & 1 &   0 &  2 &  0.0 \\
Audio                & 1 &   0 &  0 &  0.0 \\
\midrule
\textbf{Total}       & 32 & 255 & 139 & \\
\bottomrule
\end{tabular*}

\end{table}

\greybox{\textbf{\emph{Summary of RQ2:~}} Launch and floating patterns are the most effective property categories for improving bug detection. In particular, FC-002 (Character launched into sky) is cited by all seven models, and JC-001 (Vehicle launched by explosion) by five. At the \emph{class} level, character-physics and vehicle properties drive 64\% of true-positive category attributions, whereas collision properties are the dominant false-positive source (Table~\ref{tab:category-effectiveness}).}

\subsection{RQ3: \rqthree}\label{sec:rq4}

\subsubsection{FN breakdown by source}

Since wrong descriptions count as FN (\textsection~\ref{task-aligned-eval}), Table~\ref{tab:fn-sources} splits false negatives under $\tname_s$ into perception failures (the model said ``no glitch'') and description failures (it described the wrong anomaly).
For the Gemini models, wrong descriptions account for a large share of FNs: 40--56\% for the 2.5 models and as much as 76\% for \geminithreepro{}, whose aggressive flagging means most of its residual misses are anomalies it sees but misidentifies rather than fails to perceive.
For open-weight models, this fraction is much smaller (6--12\%),
since these models rarely detect anything at all: 88--94\% of their FNs
are complete perception failures. This suggests that improving open-weight model recall requires better visual understanding first, whereas \geminithreepro\ and \geminipro\ would benefit most from improved description grounding.

Under $\tname_s$, the \nmodels{} models together correctly detect 98 of the \nbuggy{} buggy clips (\detectanymodel\%) and \emph{flag} \flaganymodel\%. For 94 of the 98, a property in the title's checklist describes the bug, and in 93 a detecting model cites it. All models receive the same checklist for a game, yet other models detect \crossmodelmisslo--\crossmodelmisshi\% of each open-weight model's misses. Two authors jointly labeled the 37 clips no model detects: 18 are description failures (a model reports the event but with a different or incomplete anomaly), 10 perception failures (no model reports the bug), 6 coverage gaps (no property describes it), and 3 matcher errors (a correct description is rejected).

\greybox{\textbf{\emph{Summary of RQ3:~}}~Remaining misses stem from perception and description, not coverage: 88--94\% of open-weight false negatives are complete perception failures, whereas the Gemini models see an anomaly but misdescribe it in 40--76\% of their false negatives. Under $\tname_s$, \detectanymodel\% of buggy clips are correctly detected by at least one model, so a working property likely exists for most bugs; \flaganymodel\% are at least flagged.}

\subsection{Threats to Validity}\label{sec:threats}

\emph{Internal validity.}
Properties were derived from community-reported bugs rather than from the evaluation clips, to reduce the risk of fitting them to the test set. Two authors still revised them (Section~\ref{sec:phase3}), which may introduce bias. Gemini~2.5~Pro generated the candidate properties, which could favor the Gemini models; yet the open-weight models also gain (up to +14.8\pp{} for \iSeventyEightB{}), and the matcher is a different model. The semantic matcher (Claude Sonnet~4) was validated against independent human labels from two authors ($\kappa=0.85$ and $\kappa=0.87$, respectively), confirming almost-perfect reliability~\cite{landis1977measurement}
(Section~\ref{sec:semantic-matcher}). All models use temperature~0 to minimize output variance. 

\emph{External validity.}
Our dataset covers \ngames{} open-world games and \nclips{} clips. While carefully curated, it is limited in size. Game-specific properties need community reports, which exist only after release (internal bug reports could replace them), and human revision (Section~\ref{sec:phase3}).
Additionally, open-weight models receive discrete frames rather than
video, which may disadvantage them on temporally dense bugs (\eg brief clipping
events). 
Our generic-property condition ($\tname_g$) isolates the contribution of title-specific knowledge by supplying 32 generic properties. It improves recall for all four open-weight models---though less than $\tname_s$---showing that their gains are not an artifact of game-specific mining; for the Gemini models, however, $\tname_g$ does not improve recall, indicating that title-specific knowledge is the primary driver of their gains.

\emph{Construct validity.}
Prior binary metrics inflate accuracy by counting wrong-description predictions as correct, which affects 44--100\% of baseline label-only true positives in our data (Section~\ref{sec:rq1}). Requiring a semantic match for TP classification may undercount real anomalies that the VLM describes in terms the matcher does not recognize.

\section{Discussion}\label{sec:discussion}

\subsection{Why and When Properties Help}
\label{sec:structured_atten}
\label{sec:regression}

\noindent\textbf{Why Properties Help: Structured Visual Attention.}
Properties act as an ``attention scaffold'': without them, VLMs tend to give holistic impressions (``this looks normal'') rather than test for specific violations, whereas a checklist makes the model consider each listed bug type, much as human QA testers use checklists to avoid overlooking common issues. This is consistent with \emph{directional stimulus prompting}~\cite{li2023directional}, where task-specific cues in the prompt steer LLM attention without modifying the model.

Because 50--100\% of improved detections cite a game-specific property ID (Section~\ref{sec:rq2}), the VLM often matches a concrete pattern rather than only being primed: the game-specific checklist narrows the plausible anomalies and makes hallucinated bugs less likely, whereas the uncalibrated generic checklist inflates false positives (Section~\ref{sec:rq1}).

\noindent\textbf{When Properties Fail: Regression Analysis.}~
Under $\tname_{s}$, \gpro{} regresses on RDR2 ($-$26.3\pp) and GTA~V ($-$7.1\pp). Of its eight regressed clips in these games, three flip to ``no glitch'' because the model attributes the anomaly to normal game behavior (\eg{} reading chest smoke as a temperature effect), two report a different anomaly that fits another checklist item (\eg{} mapping a clipping bug to RDR-003 instead of a collision property), and three cite the relevant property but describe the event differently from the ground truth. Table~\ref{tab:game-knowledge-reasoning} shows the same reasoning on four clips whose outcome does not change from the baseline: rows 1--2 correctly reject checklist items on clean clips (a Sandevistan dash is not CP-004; a swaying carcass is not FC-003), while rows 3--4 dismiss real bugs as normal mechanics. Title-specific checklists thus shape how models interpret visually similar events, in both directions.

\begin{table}[t]
\caption{\label{tab:game-knowledge-reasoning}Examples of VLM reasoning in outputs of Gemini 2.5 Pro with properties
}
\centering\footnotesize

\setlength{\tabcolsep}{3pt}
\begin{tabularx}{\columnwidth}{@{}l>{\raggedright\arraybackslash}X@{}}
\toprule
\makecell[l]{\textbf{Clip, game}\\\textbf{GT, correct?}} & \textbf{VLM reasoning (excerpt)} \\
\midrule
\makecell[lt]{8qd9j1\\Cyberpunk 2077\\Clean, \checkmark} &
    ``The enemy's fast movement at 00:04 is a designed combat ability (like a Sandevistan dash), not a teleportation glitch (CP-004). [\ldots] The gameplay appears to be functioning as intended by the developers.'' \\

\midrule
\makecell[lt]{0dbmmg\\Far Cry 5\\Clean, \checkmark} &
  ``I considered FC-003 (Corpse or dead body animation anomaly). However, the animal is not twitching or moving unnaturally; it is simply hanging and swaying, which is physically plausible for an object suspended by a rope. This appears to be an intentional part of the game's environment rather than a physics glitch.'' \\

\midrule
\makecell[lt]{5et06l\\Skyrim\\Buggy, $\times$} &
  ``SK-001 is not present, as no creature is launched unnaturally into the sky; the skeletal dragon is pushed back by a shout, which is a normal game mechanic.'' \\
\midrule
\makecell[lt]{g3vn3b\\Just Cause 3\\Buggy, $\times$} &
   ``I considered JC-003 (Destroyed wreckage floats in air). However, the wreckage [\ldots] follows a clear ballistic trajectory [\ldots]. This type of exaggerated physics is a core and intended feature of the Just Cause series gameplay, not a glitch.'' \\

\bottomrule
\end{tabularx}

\end{table}

\begin{figure*}[t]
\centering
\captionsetup[subfloat]{farskip=0pt}
\subfloat[shipping containers]{\includegraphics[width=0.192\textwidth,trim=0 55 0 55,clip]{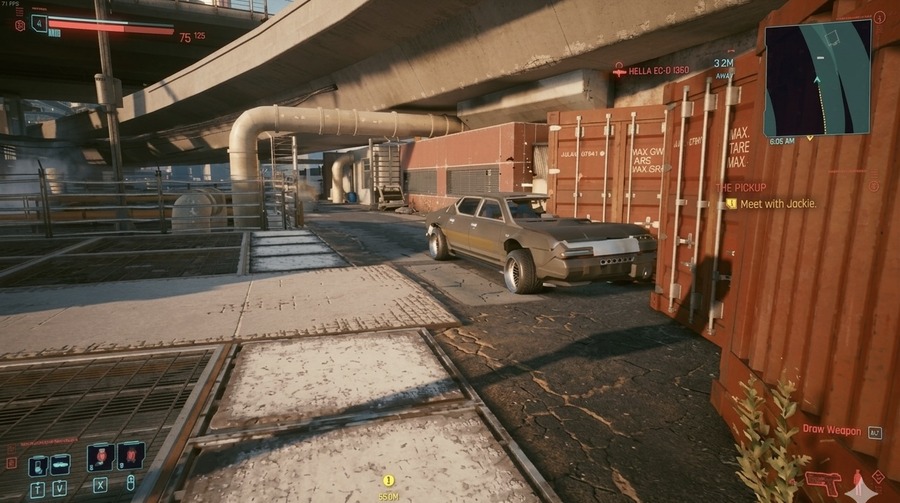}}\hfill%
\subfloat[another vehicle]{\includegraphics[width=0.192\textwidth,trim=0 55 0 55,clip]{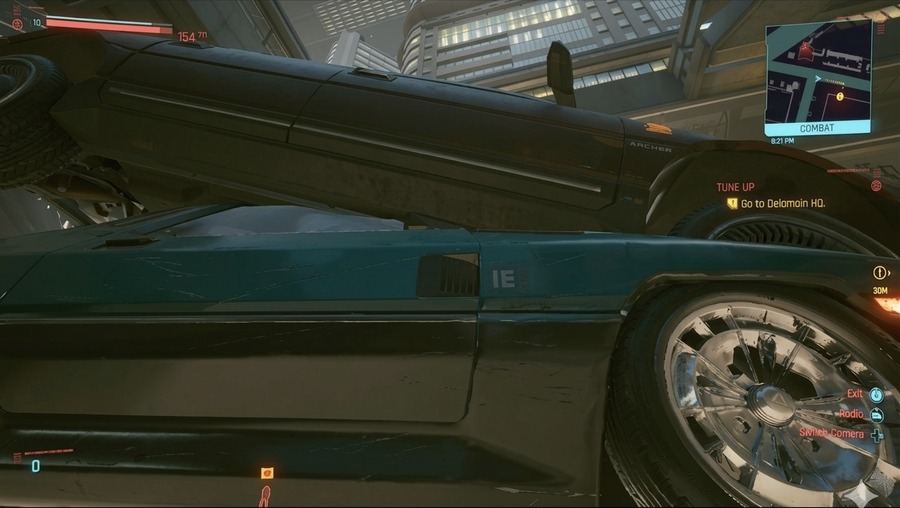}}\hfill%
\subfloat[a debris pile]{\includegraphics[width=0.192\textwidth,trim=0 55 0 55,clip]{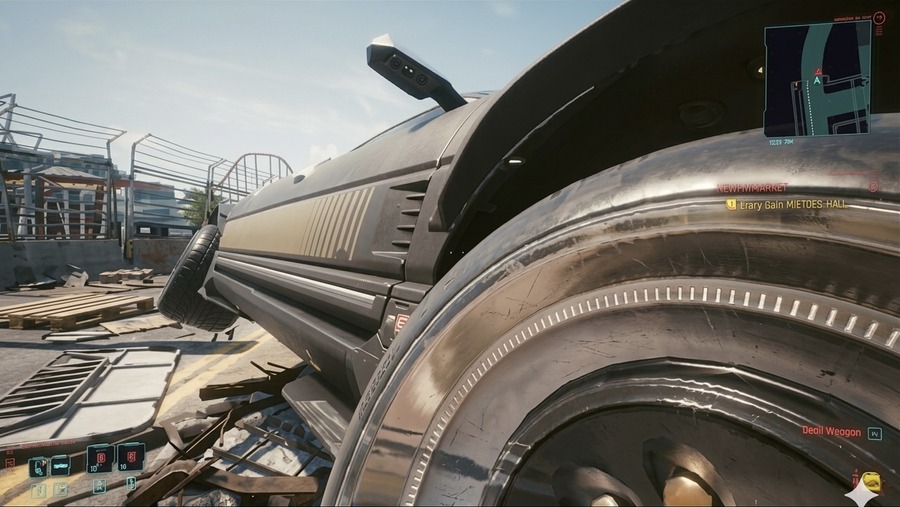}}\hfill%
\subfloat[ground under a tanker]{\includegraphics[width=0.192\textwidth,trim=0 55 0 55,clip]{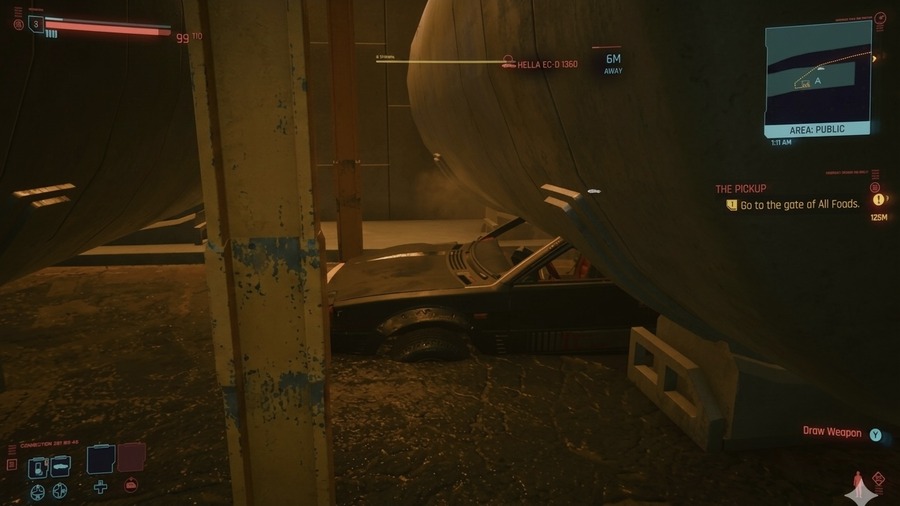}}\hfill%
\subfloat[a fence]{\includegraphics[width=0.192\textwidth,trim=0 55 0 55,clip]{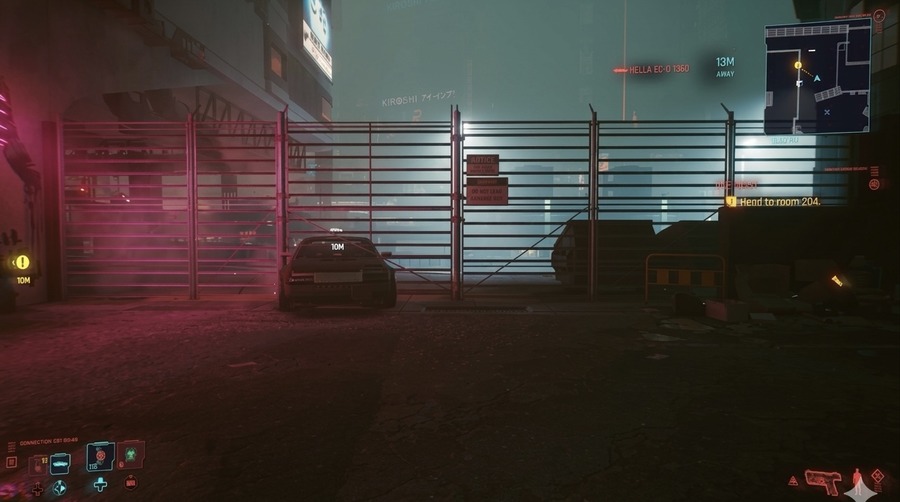}}

\caption{The game-specific property \textbf{CP-001} (``Vehicle clips through solid object'') flags five different collision bugs in independent Cyberpunk~2077 clips. Frames are cropped screenshots from the original clips, upscaled with Gemini for readability (see Acknowledgment).}
\label{fig:property-breadth}
\end{figure*}

\noindent\textbf{Generalization beyond mined reports.}
First, coverage is not the main limit on recall: \crossmodelmisslo--\crossmodelmisshi\% of each open-weight model's misses are clips that another model with the same checklist detects (Section~\ref{sec:rq4}), so detection depends on whether the VLM sees the violation, not on whether the bug was mined before. Second, the catalog generalizes beyond its source reports. The generic properties name no title-specific objects yet improve recall for every open-weight model ($\tname_g$, +3.7 to +6.7\pp{}, Table~\ref{tab:main-results}; pooled across these models, it improves recall on nine of ten games and reduces it on none), and the same property types recur across titles on a shared engine (Table~\ref{tab:engine-transfer}). A property such as ``creature launched into sky'' therefore flags new instances of the same violation that were not in the mined reports. Figure~\ref{fig:property-breadth} makes this concrete: the single property CP-001 fires on five visually distinct violations in Cyberpunk~2077, rather than matching one reported instance.

\subsection{Practical Implications}

\noindent\textbf{Property augmentation is a low-cost intervention.} The game-specific property prompt improves recall and precision on every model (Section~\ref{sec:rq1}) without training data, engine access, or model modifications: it suffices to mine community bug reports per title, distill them into a manually validated property checklist, and prepend it to the VLM prompt.

\noindent\textbf{Properties can outperform upgrading to a larger model.} $\tname_{s}$ with \gflash{} (40.0\% recall) surpasses unguided \geminipro{} (31.9\%) at 3.5$\times$ lower cost per clip (\$0.0026 vs.\ \$0.0091 for the logged input and output tokens at published pricing~\cite{googlepricing2025}, excluding unlogged thinking tokens) and nearly matches property-augmented \geminipro{} (41.5\%). The guided cost includes the $\approx$620 input tokens the checklist adds per clip on average, suggesting that for cost-sensitive QA pipelines, property augmentation of smaller models should be considered before scaling to larger ones.

\noindent\textbf{Prioritize property mining for physics-heavy or distinctive titles.} Games with extreme or unique mechanics (\eg{} vehicle launches, airborne states) show the largest gains, likely because properties map cleanly onto their failure modes and more effectively distinguish bugs from intended behavior.

\noindent\textbf{Adopt description-aware evaluation, not just binary accuracy.} Label-only metrics count misdescribed reports as true positives (Section~\ref{sec:rq1}), systematically overestimating real-world utility; description-aware metrics (\textsection~\ref{task-aligned-eval}) should be the primary benchmark for VLM-based QA.

\noindent\textbf{Match improvement strategy to model type.} \gthreepro{} and \gpro{} fail mainly through incorrect descriptions---a grounding problem~\cite{rohrbach2019objecthallucinationimagecaptioning}---while \gflash{} and the open-weight models fail mainly through perception (Section~\ref{sec:rq4}); the former benefit from greater property specificity, the latter from stronger visual understanding (\eg{} higher frame rates, fine-tuning).

\vspace{-3pt}

\section{Related Work}\label{sec:related}

\noindent\textbf{Visual Bug Detection in Games.}
\emph{Learning-based detectors} range from CNNs trained on rendered glitches~\cite{ling2020deep} and LSTM-based anomaly detection over gameplay frames~\cite{azizi2024astrobug} to CLIP zero-shot retrieval~\cite{taesiri2022clip} and Inspector, which pairs pixel-based detection with an RL exploration agent~\cite{liu2022inspector}; none explains the anomaly in natural language.

\emph{VLM-based approaches} describe anomalies in natural language without task-specific training: GlitchBench~\cite{glitchbench2024} and VideoGameQA-Bench~\cite{videogameqabench2025} show that even large VLMs miss roughly 20--90\% of bugs without domain guidance, and GlitchAgent~\cite{glitchagent2025} adds a multi-stage pipeline that generates and tracks glitch hypotheses over time. GliDe~\cite{zheng2026glide} adds agentic reasoning and also scores the semantic fidelity of glitch descriptions. None guides the VLM with explicit properties of correct gameplay.

\tname{} instead injects physics-grounded knowledge into the prompt, which keeps it model-agnostic, training-free, and complementary to these pipelines; unlike GlitchBench~\cite{glitchbench2024}, we evaluate video clips rather than static images.


\noindent\textbf{Runtime Verification.}
Runtime verification monitors an execution trace against a specification and has been applied to games by instrumenting the game code~\cite{varvaressos2014runtime}; \tname{} instead treats the rendered video as the trace and the VLM as the monitor, with no engine access.

\noindent\textbf{Metamorphic Testing.}
Metamorphic testing (MT) also addresses the oracle problem, but relates the outputs of a source input and a transformed follow-up input~\cite{chen1998metamorphic,segura2016survey} rather than checking a property of one execution. It has been applied in many domains~\cite{deeptest2018,ribeiro2020beyond,gao2023chat,le2014compiler,lidbury2015many,segura2018metamorphic,rigger2020detecting} and in games, to the move decisions of an AI chess engine~\cite{liaqat2020chess} and to shader compilers, where GraphicsFuzz flags a bug when a semantics-preserving shader transformation changes the rendered image~\cite{donaldson2017graphicsfuzz}. Property-based testing checks properties on randomly generated inputs~\cite{claessen2000quickcheck}, and invariant inference mines them from execution traces~\cite{ernst2001daikon}; \tname{} instead derives properties from bug reports and checks them on recorded gameplay.

\tname{} instead checks high-level gameplay-physics properties in the rendered video, on a single trace with the VLM as the monitor; a metamorphic variant that re-renders a clip under a viewpoint or lighting change and requires the same bug verdict is future work.

\noindent\textbf{LLM-as-a-Judge in Game QA.}
GlitchBench~\cite{glitchbench2024} uses an LLM judge (Llama-2-70B) whose judgments are sometimes misled by superficial cues, and VideoGameQA-Bench~\cite{videogameqabench2025} uses OpenAI's o3 only for its separate bug-report tasks, so its glitch-detection scores remain label-only.

\tname{} instead folds the judge into the confusion matrix (\textsection~\ref{task-aligned-eval}), counting misdescribed predictions as FN or FP; since VLMs hallucinate descriptions~\cite{Wu2025GenerateButVerify,rohrbach2019objecthallucinationimagecaptioning}, this is stricter than label-only metrics.

\vspace{-3pt}

\section{Conclusion}\label{sec:conclusion}

We introduce \tname{}, a property-testing technique for video games that encodes physics-grounded visual properties as structured VLM prompts. \tname{} mines \nmrs{} properties (\ngeneric{} generic and \ngamespecific{} game-specific across \ngames{} titles) via a semi-automated pipeline, requiring no training data or engine access. Evaluation shows that \geminiflash{} augmented with game-specific properties
(40.0\% recall) surpasses unguided \geminipro{} (31.9\%), showing that a smaller model can outperform a larger one through domain knowledge alone at 3.5$\times$ lower logged token cost per clip~\cite{googlepricing2025}.

Game-specific properties also cut incorrect bug reports (\geminiflash{}: 64.6\% to 47.1\% of its reports) and raise recall (+5.2 to +14.8\pp{}) and precision on all seven models. Because 44--100\% of baseline ``true positives'' under label-only metrics carry wrong descriptions, we recommend description-aware metrics as the primary measure for VLM-based QA.

\section*{Data Availability}
The replication package is available online~\cite{metaglitch-replication-package}.

 \section*{Acknowledgment}
 We used Gemini to upscale and brighten the frames in Fig.~\ref{fig:bug-examples} and Fig.~\ref{fig:property-breadth} for readability. The replication package includes the original frames.

\balance
\bibliographystyle{IEEEtran}
\bibliography{ref}

\end{document}